\documentclass[reprint,superscriptaddress,aps,pra,amsmath,amssymb,floatfix,longbibliography]{revtex4-2}
\usepackage{graphicx,bm,booktabs}
\usepackage{placeins}
\usepackage[colorlinks=true,allcolors=blue]{hyperref}
\newtheorem{proposition}{Proposition}
\newcommand{\GHZ}{\mathrm{GHZ}}
\newcommand{\Rea}{\operatorname{Re}}
\begin{document}
\title{Bell-inequality detection gaps and optimal weak measurements in multipartite nonlocality sharing}
\author{Wen-Long Qiao}
\affiliation{School of Physics and Astronomy and Yunnan Key Laboratory for Quantum Information, Yunnan University, Kunming 650500, China}
\author{Jiang-Zhen Guo}
\affiliation{School of Physics and Astronomy and Yunnan Key Laboratory for Quantum Information, Yunnan University, Kunming 650500, China}
\author{Li-Wen Bai}
\affiliation{School of Physics and Electronic Information, Yunnan Normal University, Kunming 650500, China}
\author{Tian-Xi Xu}
\affiliation{School of Physics and Astronomy and Yunnan Key Laboratory for Quantum Information, Yunnan University, Kunming 650500, China}
\author{Qing Chen}\email{chenqing@ynu.edu.cn}
\affiliation{School of Physics and Astronomy and Yunnan Key Laboratory for Quantum Information, Yunnan University, Kunming 650500, China}
\author{Liu-Jun Wang}\email{ljwangq@ynu.edu.cn}
\affiliation{School of Physics and Astronomy and Yunnan Key Laboratory for Quantum Information, Yunnan University, Kunming 650500, China}
\begin{abstract}
Weak sequential measurements allow several observers to share the Bell nonlocality of a single entangled source, but whether sharing is detected depends on the Bell inequality tested and on how measurement strength is allocated. We consider a Greenberger--Horne--Zeilinger (GHZ) state, possibly mixed with white noise, with two sequential observers at every site: the first uses binary square-root L\"uders instruments and the second measures projectively, both along aligned orthogonal equatorial axes. Because all lower-order marginals are uniform, the Werner--Wolf--\.{Z}ukowski--Brukner criterion decides exactly whether each observer combination is Bell local. For four parties it reveals a large detection gap: at fixed axes, a single full-correlation inequality detects nonlocality of all 16 combinations from a numerically located setting probability $p\simeq0.557$, whereas the real-part Mermin inequality, equivalent on these distributions to the Mermin--Ardehali--Belinskii--Klyshko (MABK) inequality, does so only above $p\simeq0.932$. With equal setting probabilities and one weak and one projective setting (the weak--projective family), complete four-party sharing is excluded analytically for every total equatorial phase, whereas the same family shares MABK nonlocality without bias for every even $n\geq16$. For every even $n$ and fixed $0<p<1$, we prove that a unique pair of weak strengths maximizes the smallest MABK value; it does not depend on $n$ or on any positive visibility. At $p=0.85$ these strengths achieve complete sharing throughout the visibility window between the two families' MABK thresholds, where every weak--projective strength leaves some combination Bell local.
\end{abstract}
\maketitle
\postdisplaypenalty=10000
\clubpenalty=10000
\raggedbottom

\section{Introduction}\label{sec:intro}
Bell inequalities distinguish quantum correlations from fully local hidden-variable models~\cite{PhysicsPhysiqueFizika.1.195,CHSH1969,RevModPhys.86.419}. Sequential sharing asks how this resource survives measurements on a subsystem that is passed to later observers. It therefore connects nonlocality to the tradeoff between information gain and measurement disturbance~\cite{FuchsPeres1996,Banaszek2001}. Silva \textit{et al.} established sharing on one measured wing~\cite{PhysRevLett.114.250401}; restrictions for unbiased single-parameter measurements~\cite{Mal2016} and protocols with arbitrarily many observers~\cite{PhysRevLett.125.090401} show how strongly the answer depends on the measurement assumptions. The number of settings and the mixedness of the source provide further relevant constraints~\cite{Das2019}. A recent review surveys sharing and its extensions to other quantum correlations~\cite{Cai2025}.

The objective and operational choices also matter. Active and passive sharing have different measurement requirements~\cite{Ren2019}, and optimized sharing has been observed even when the earlier measurement is close to projective~\cite{Feng2020}. Sequential measurements additionally motivate randomness-certification protocols~\cite{Curchod2017}, whose experimental performance is sensitive to state imperfections~\cite{Foletto2021}. These applications require their own certification analysis beyond a shared Bell violation. When several wings are recycled, every combination of early and late observers must retain a violation. Setting bias can enable bilateral sharing~\cite{PhysRevA.104.L060201,Cheng2022}, but its role must be stated for the instrument family and Bell test used.

Multipartite sharing is already established. Saha \textit{et al.} analyzed sequential sharing of standard and genuine tripartite nonlocality on one wing~\cite{Saha2019}. Ren \textit{et al.} demonstrated simultaneous Mermin--Ardehali--Belinskii--Klyshko (MABK) violations for all eight combinations in a three-qubit trilateral scenario~\cite{PhysRevA.105.052221}. Shen and Li treated unbounded sharing in multipartite single- and double-chain settings~\cite{PhysRevA.110.012217}, while Sun \textit{et al.} used unequal-sharpness strategies for generalized GHZ states with $m$ measured wings to extend the number of sequential observers and the admissible state range~\cite{Sun2024}. Tripartite projective-measurement protocols also show that setting bias and the target notion of nonlocality must be specified together~\cite{Xu2024}. These observer-number and existence results provide the setting for a complementary question: with two observers fixed at every site, which distributions remain nonlocal, which Bell inequality detects them, and which strengths and setting bias maximize the weakest violation over all mixed combinations? Genuine multipartite nonlocality uses a stronger exclusion target than the fully local models considered here~\cite{Svetlichny1987,Bancal2013}; its sequential sharing has also been studied~\cite{Hossain2026}.

The state transformation is a separate part of this question. Quantum instruments specify both outcome probabilities and state changes~\cite{DaviesLewis1970}; measurement effects alone do not fix the disturbance. Nondisturbance and joint measurability are distinct notions~\cite{HeinosaariWolf2010}, and a recent recycling framework explicitly tracks instrument-dependent backaction~\cite{CaiSongRen2026}. Randomness-assisted projective protocols can recycle nonlocality~\cite{Steffinlongo2022,Sasmal2024}, and the relation between incompatibility and disturbance has been examined in tripartite sharing~\cite{Bhowmick2026}.

Optical demonstrations include weak-measurement Bell sharing~\cite{Schiavon2017,Hu2018,Feng2020}, sequential measurements of noncommuting Pauli observables~\cite{Chen2019}, and projective sharing assisted by classical randomness~\cite{Huo2026}. Sustained entanglement and nonlocality have also been certified along adaptive sequences~\cite{Foletto2020}. Here we specify a square-root instrument with no classical feed-forward and retain its axes throughout each strength optimization. Source preparation noise is modeled separately from the noisy transmission channels studied in Ref.~\cite{Li2026}.

Within a specified two-layer instrument model, we determine when every observer combination violates a chosen Bell polynomial and when each resulting conditional distribution is Bell nonlocal. A shared violation of one Bell inequality is sufficient for all selected distributions to be nonlocal, whereas failure to violate that inequality does not establish a local model. For our equatorial GHZ correlations, the Werner--Wolf--\.{Z}ukowski--Brukner (WW\.{Z}B) full-correlation criterion~\cite{WernerWolf2001,ZukowskiBrukner2002} becomes necessary and sufficient for locality of the entire distribution of each chosen combination. Its symmetry reduction makes all observer classes directly computable. This permits comparisons of Bell-inequality detection on the same physical distributions, without changing the axes to improve the test. On these distributions the normalized values of the even-party real-part Mermin and MABK polynomials at the same axes agree up to a sign, so the comparison is between phases as well as between inequalities. We call the parameter range in which every selected distribution is Bell nonlocal but a chosen Bell inequality fails to detect complete sharing the detection gap of that inequality.

Within this framework we obtain four results. First, complete sharing with equal setting probabilities is excluded analytically in the four-party weak--projective family for every total equatorial phase, whereas for every even $n\geq16$ the MABK test already shares without bias. Second, with biased settings at fixed axes ($T=0$), one WW\.{Z}B inequality detects four-party complete sharing from the numerically located onset of the complete criterion, whereas the Mermin polynomial at the same axes requires much stronger bias. Third, for every fixed $0<p<1$ a unique pair of weak strengths maximizes the minimum even-party MABK value; the pair is independent of even system size and of any positive source visibility, and the optimization factorizes across sites. Fourth, at $p=0.85$ and the MABK reference phase, these strengths achieve complete MABK sharing throughout the visibility window in which every weak--projective strength leaves some combination Bell local; we prove that this window is exactly the interval between the two MABK thresholds. The Bell family and the instrument are established ingredients; the results concern their complete-combination analysis and strength allocation in this fixed model. The Supplemental Material~\cite{supplement} provides the proofs, the even- and odd-party MABK formulas, the white-noise sharing conditions, and the numerical procedures used to locate the sharing boundaries.

\section{Sequential model and sharing targets}\label{sec:model}
\subsection{Bell locality and the tested correlations}
For a fixed choice of one observer at each site, Bell locality means that the conditional probabilities admit
\begin{equation}
 P^{\boldsymbol\chi}(\boldsymbol a|\boldsymbol x)
 =\int d\xi\,\mu_{\mathrm h}(\xi)
   \prod_{j=1}^{n}P_{j,\chi_j}(a_j|x_j,\xi).
 \label{eq:bell_local_model}
\end{equation}
Here $n$ is the number of sites, $\boldsymbol\chi\in\{1,2\}^n$ selects the first or second observer at each site, and $\boldsymbol a$ and $\boldsymbol x$ collect their outcomes $a_j=\pm1$ and settings $x_j=0,1$. The shared classical variable $\xi$ has a nonnegative normalized density $\mu_{\mathrm h}$ independent of the settings; each normalized local response $P_{j,\chi_j}$ depends only on the local setting and $\xi$. A distribution is Bell nonlocal if it has no such representation. 

The full correlator and a normalized linear Bell parameter are
\begin{equation}
\begin{aligned}
 E^{\boldsymbol\chi}(\boldsymbol x)
 &=\sum_{\boldsymbol a}\left(\prod_j a_j\right)
       P^{\boldsymbol\chi}(\boldsymbol a|\boldsymbol x),\\
 B_{\boldsymbol\chi,X}
 &=\sum_{\boldsymbol x}\beta^X_{\boldsymbol x}
       E^{\boldsymbol\chi}(\boldsymbol x),
 \qquad |B_{\boldsymbol\chi,X}|\leq1
 \quad\text{(Bell local)}.
\end{aligned}
 \label{eq:bell_parameter_definition}
\end{equation}
Here $E^{\boldsymbol\chi}$ is the conditional mean of the product of the $n$ recorded outcomes. The label $X$ specifies the Bell inequality, and its real coefficients $\beta^X_{\boldsymbol x}$ are normalized so that the largest absolute value over deterministic local responses is $1$. Thus $B_{\boldsymbol\chi,X}$ is a scalar obtained from correlations, and $|B_{\boldsymbol\chi,X}|>1$ excludes the fully local model in Eq.~\eqref{eq:bell_local_model}.

Throughout this work, multipartite Bell nonlocality means exclusion of the fully local model~\eqref{eq:bell_local_model}; genuine multipartite nonlocality requires stronger tests allowing correlations within groups~\cite{Bancal2013}. Locality is assessed separately for each selected combination, not for the whole time-ordered sequence of measurements~\cite{Gallego2014}.

\subsection{State, instruments, and effective observables}
We use the real GHZ state~\cite{GHZ1990}
\begin{equation}
 |\GHZ_n\rangle=\frac{|0\rangle^{\otimes n}+|1\rangle^{\otimes n}}{\sqrt2},
 \qquad n\geq2.
 \label{eq:state}
\end{equation}
To include imperfect source preparation, we take a Werner-type GHZ mixture,
\begin{equation}
 \rho_v=v|\GHZ_n\rangle\langle\GHZ_n|+(1-v)\frac{I_{2^n}}{2^n},
 \qquad 0\leq v\leq1.
 \label{eq:noise}
\end{equation}
Here $v$ is the source visibility and $I_{2^n}$ the identity on the $n$-qubit Hilbert space.
Each site $j$ contains two successive observers $O_j^{(1)}$ and $O_j^{(2)}$. Each returns an outcome $a_j=\pm1$ for a setting $x_j=0,1$. Both sequential outcomes are recorded in every source trial. The combination $\boldsymbol\chi$ specifies the selected observers; $l$ denotes the number selected from the second sequence. All $2^n$ combinations are included in the sharing target and can be evaluated from the same records.

Both observers at site $j$ use the same orthogonal equatorial axes,
\begin{equation}
\begin{aligned}
 M_{j,0}&=\cos\theta_j\,\sigma_x+\sin\theta_j\,\sigma_y,\\
 M_{j,1}&=-\sin\theta_j\,\sigma_x+\cos\theta_j\,\sigma_y,
 \qquad T=\sum_j\theta_j.
\end{aligned}\label{eq:axes}
\end{equation}
Here $\theta_j$ is the local azimuth and $T$ the total equatorial phase.
The first observer uses strengths $(G_1,G_2)\in[0,1]^2$, common across sites, and the specific square-root L\"uders instrument~\cite{Lueders2006,PhysRevLett.114.250401,Cheng2022}
\begin{equation}
 K_{a|x}^{(j)}=\sqrt{\frac{I+aG_{x+1}M_{j,x}}2},
 \qquad F_i=\sqrt{1-G_i^2}.
 \label{eq:kraus}
\end{equation}
Here $K_{a|x}^{(j)}$ is the Kraus operator for outcome $a$ and setting $x$ at site $j$. The strengths $G_1,G_2$ control outcome information; the quality factors $F_1,F_2$ quantify the transverse coherence retained by this instrument.
Settings $0$ and $1$ have probabilities $p$ and $1-p$, with $0<p<1$. Settings are independent of the source, of earlier records, and of settings at other sites. First-observer records are averaged without postselection when a second observer is selected. Second observers perform projective measurements and choose their two settings with equal probability. They receive no classical setting or outcome from the first observer and use no feed-forward. Temporal influence carried by the local quantum system is allowed; communication between different sites during a Bell trial is excluded. Observer independence here is an operational restriction, not statistical independence of their outcomes.
The averaging retains every earlier outcome. Outcome-filtered protocols that reveal hidden nonlocality~\cite{Popescu1995} address a different operational distribution.

The nonselective first measurement induces
\begin{equation}
\begin{aligned}
 \mathcal E_{j,x}(\rho)&=\frac{1+F_{x+1}}2\rho
       +\frac{1-F_{x+1}}2M_{j,x}\rho M_{j,x},\\
 \mathcal E_j&=p\mathcal E_{j,0}+(1-p)\mathcal E_{j,1}.
\end{aligned}\label{eq:channel}
\end{equation}
Here $\mathcal E_{j,x}$ is the state transformation after averaging both outcomes of setting $x$; $\mathcal E_j$ additionally averages the earlier setting. This channel determines the disturbance seen by the second observer.
The effective outcome observables in the initial state are
\begin{equation}
\begin{aligned}
 \widetilde M_{j,0}^{(1)}&=G_1M_{j,0},&
 \widetilde M_{j,1}^{(1)}&=G_2M_{j,1},\\
 \widetilde M_{j,0}^{(2)}&=q_1M_{j,0},&
 \widetilde M_{j,1}^{(2)}&=q_2M_{j,1},\\
 q_1&=p+(1-p)F_2,&q_2&=1-p+pF_1.
\end{aligned}\label{eq:effective}
\end{equation}
The operator $\widetilde M_{j,x}^{(r)}$ reproduces the mean outcome of observer $r=1,2$ when evaluated in the initial state. The coefficients $q_1,q_2$ are the second-observer attenuation factors after the earlier setting and outcome have been averaged.
For example, a nonselective setting-$1$ measurement attenuates the orthogonal setting-$0$ axis by $F_2$, explaining the cross dependence. The experimental outputs remain $\pm1$; the factors in Eq.~\eqref{eq:effective} rescale average outcomes, not the local Bell bounds.

We distinguish the equal-strength unbiased family, $p=1/2$, $G_1=G_2=G$, from the weak--projective family, $G_1=G$, $G_2=1$. In the latter,
\begin{equation}
 (q_1,q_2)=(p,q),\qquad q=1-p+p\sqrt{1-G^2}.
 \label{eq:wp}
\end{equation}
Here $G$ is the strength of the weak setting and $q$ is the retained amplitude of the second observer's setting-$1$ mean. The earlier setting-$1$ measurement is projective in this family.
Varying $p$ inside this family changes only the setting selection; comparing it with equal-strength measurements also changes the strengths.

\subsection{Conditional distributions and normalized Bell parameters}
For a selected combination, its pure-source full correlation is
\begin{equation}
 E^{\boldsymbol\chi}(\boldsymbol x)
 =\cos\!\left(T+\frac{\pi|\boldsymbol x|}{2}\right)
     \prod_j s_j^{1-x_j}t_j^{x_j}.
 \label{eq:correlation}
\end{equation}
Here $|\boldsymbol x|=\sum_jx_j$ counts setting-$1$ choices. The amplitude pair is $(s_j,t_j)=(G_1,G_2)$ for a first observer and $(q_1,q_2)$ for a second observer. Their product scales the conditional outcome-product mean defined in Eq.~\eqref{eq:bell_parameter_definition}.
For the GHZ state, a product of equatorial observables on a nonempty proper subset flips only that subset of computational-basis bits and has zero expectation. Hence
\begin{equation}
 P^{\boldsymbol\chi}(\boldsymbol a|\boldsymbol x)
 =2^{-n}\left[1+E^{\boldsymbol\chi}(\boldsymbol x)\prod_j a_j\right].
 \label{eq:distribution}
\end{equation}
Here $P^{\boldsymbol\chi}$ is the conditional probability of the outcome string $\boldsymbol a$ given $\boldsymbol x$. The factor $2^{-n}$ gives normalization, and the outcome-product term is the only nonuniform contribution because every nonempty proper-subset correlator vanishes.
For compactness, correlators and Bell values without an explicit visibility argument denote their pure-component values, $v=1$. The distribution produced by the actual noisy source is
\begin{equation}
 P^{\boldsymbol\chi}(\boldsymbol a|\boldsymbol x;v)
 =2^{-n}\left[1+vE^{\boldsymbol\chi}(\boldsymbol x)\prod_j a_j\right].
 \label{eq:distribution_noisy}
\end{equation}
The effective local observables in Eq.~\eqref{eq:effective} are unchanged by $v$; source noise changes their joint expectation values. Sections~\ref{sec:criterion} and \ref{sec:optimization} give the pure-source benchmarks, and Sec.~\ref{sec:noise} derives the visibility-dependent sharing regions.
Every proper-subset marginal distribution is uniform. Homogeneous strengths make the values below depend on $l$, not on the particular selected sites; we define $E_l$ with second observers at the first $l$ sites, and the other members of the class follow by permuting the inputs.

We use Bell parameters normalized to the fully local bound $1$, as in Eq.~\eqref{eq:bell_parameter_definition}. For the real-part Mermin polynomial~\cite{Mermin1990},
\begin{equation}
\begin{aligned}
 \mathcal M_n&=\Rea\bigotimes_j(A_{j,0}+iA_{j,1}),\\
 C_{n,\mathrm M}&=\begin{cases}2^{(n-1)/2},&n\text{ odd},\\2^{n/2},&n\text{ even},\end{cases}\\
 B_{l,\mathrm M}^{(n)}&=\langle\mathcal M_n\rangle/C_{n,\mathrm M}.
\end{aligned}\label{eq:mermin_def}
\end{equation}
Here $\mathcal M_n$ is the Hermitian Mermin Bell operator, $C_{n,\mathrm M}$ is its deterministic local bound, and $B_{l,\mathrm M}^{(n)}$ is its dimensionless expectation for a class with $l$ second observers. The condition $|B_{l,\mathrm M}^{(n)}|>1$ is a Bell-inequality violation.
The real-part operation means $\Rea O=(O+O^\dagger)/2$, and the $A_{j,x}$ denote the actual outcome observables used in the polynomial. For a class with $l$ second observers define the algebraic amplitude products
\begin{equation}
 P_\pm(l)=(G_1\pm G_2)^{n-l}(q_1\pm q_2)^l,
 \label{eq:products}
\end{equation}
which collect the contributions of the two GHZ coherence branches; they are not outcome probabilities. At $T=0$,
\begin{equation}
 B_{l,\mathrm M}^{(n)}=\frac{P_+(l)+P_-(l)}{2C_{n,\mathrm M}},
 \label{eq:mermin_value}
\end{equation}
which gives the normalized Mermin parameter for every observer class $l=0,\ldots,n$.
For MABK~\cite{Mermin1990,Ardehali1992,Belinskii1993}, use $\mathcal B_1=A_{1,0}$ and
\begin{equation}
\begin{aligned}
 \mathcal B_k=\tfrac12\big[&\mathcal B_{k-1}\otimes(A_{k,0}+A_{k,1})\\
 &+\mathcal B'_{k-1}\otimes(A_{k,0}-A_{k,1})\big],
\end{aligned}
 \label{eq:mabk_rec}
\end{equation}
where the prime interchanges settings everywhere. Its local bound is $1$ and ideal GHZ value is $2^{(n-1)/2}$. GHZ extremal values and the spectral structure of multipartite Bell operators have been studied in Refs.~\cite{GisinBechmann1998,ScaraniGisin2001}. With $B_{l,\mathrm B}^{(n)}=\langle\mathcal B_n\rangle$ and $\phi_n=(n-1)\pi/4$, the sequential distributions give, for every total phase $T$,
\begin{equation}
\begin{aligned}
 B_{l,\mathrm B}^{(n)}=2^{-(n+1)/2}\big[&P_+(l)\cos(T+\phi_n)\\
 &+P_-(l)\cos(T-\phi_n)\big].
\end{aligned}
 \label{eq:mabk_general}
\end{equation}
This is the MABK counterpart of Eq.~\eqref{eq:mermin_value}; the derivation is given in the Supplemental Material. For projective measurements $P_+=2^n$ and $P_-=0$, so the ideal value is maximal at the reference phase $T=-\phi_n$, which is retained during strength optimization. There
\begin{equation}
 B_{l,\mathrm B}^{(n)}=2^{-(n+1)/2}
 \left[P_+(l)+\cos\frac{(n-1)\pi}{2}\,P_-(l)\right],
 \label{eq:mabk_ref}
\end{equation}
and the difference product drops out for even $n$. At $T=0$ both cosines in Eq.~\eqref{eq:mabk_general} equal $\cos\phi_n$. For even $n$, $|\cos\phi_n|=1/\sqrt2$, and therefore $B_{l,\mathrm B}^{(n)}=\pm B_{l,\mathrm M}^{(n)}$ on the present distributions ($-$ for $n=4$). The two Bell polynomials have different coefficients, but their normalized values on these distributions differ only through the total phase; comparisons below are made at $T=0$ and at the MABK reference phase $T=-\phi_n$.

Complete sharing detected by one Bell inequality $X$ means that every selected observer combination violates it; on the positive branch used here this is $\min_l B_{l,X}^{(n)}>1$. Satisfying this one inequality in any class does not establish Bell locality of that class. A complete locality test must consider the entire relevant Bell-inequality family.

\section{Complete Bell locality and four-party detection gaps}\label{sec:criterion}
\subsection{Locality of each entire distribution}
At fixed settings, fully local correlations form the convex hull of deterministic response functions. This links Bell inequalities with joint probability representations~\cite{Fine1982} and correlation-polytope geometry~\cite{Pitowsky1991}.
Define the Walsh transform
\begin{equation}
 f_l(\boldsymbol s)=2^{-n}\sum_{\boldsymbol x}
 (-1)^{\boldsymbol s\cdot\boldsymbol x}E_l(\boldsymbol x),
 \qquad \Lambda_l=\sum_{\boldsymbol s}|f_l(\boldsymbol s)|.
 \label{eq:walsh}
\end{equation}
Here $\boldsymbol s\in\{0,1\}^n$ labels the Walsh basis and $f_l$ is the real transform of the full correlator. The scalar $\Lambda_l$ is the sum of its absolute coefficients. It is a nonlinear summary of the complete WW\.{Z}B family, rather than a Hermitian state operator or a single linear Bell expression.
The WW\.{Z}B theorem states that $\Lambda_l\leq1$ is necessary and sufficient for a local model of these full correlators~\cite{WernerWolf2001,ZukowskiBrukner2002}. Uniform proper-subset marginals make it a complete Bell-locality test for the full distribution in the present model.

\begin{proposition}\label{prop:local}
For the distributions in Eq.~\eqref{eq:distribution_noisy}, $P_l(v)$ is fully local if and only if $v\Lambda_l\leq1$. Therefore every selected observer combination is nonlocal if and only if $v\min_{l=0,\ldots,n}\Lambda_l>1$.
\end{proposition}
\emph{Proof.} The Walsh transform of $vE_l$ is $vf_l$, so the full-correlation locality condition is $v\Lambda_l\leq1$. A local distribution necessarily satisfies it. Conversely, take a local model reproducing $vE_l$ and multiply its local outputs by shared random signs $r_j$, sampled independently of the inputs and uniformly subject to $\prod_jr_j=1$. This local randomization preserves the full correlator and removes every nonempty proper-subset correlator, reproducing Eq.~\eqref{eq:distribution_noisy}. \hfill$\square$

The proposition tests each selected conditional distribution against Eq.~\eqref{eq:bell_local_model}. Its completeness uses the uniform marginals. Different classes may violate different WW\.{Z}B inequalities when $\Lambda_l>1$; one common inequality for all classes is a separate sufficient construction.
For comparison, the two-qubit CHSH criterion~\cite{Horodecki1995} optimizes measurement directions for a given state. Our criterion keeps the physical directions fixed and tests the resulting distributions.

The product structure reduces its evaluation. With $m=n-l$,
\begin{equation}
\begin{aligned}
 \Lambda_l={}&2^{-n}\sum_{k=0}^{m}\sum_{h=0}^{l}\binom{m}{k}\binom{l}{h}\\
 &\times\Big|\Rea\big[e^{iT}(G_1+iG_2)^{m-k}(G_1-iG_2)^k\\
 &\qquad\times(q_1+iq_2)^{l-h}(q_1-iq_2)^h\big]\Big|.
\end{aligned}\label{eq:ww_binomial}
\end{equation}
Here $m=n-l$ is the number of first observers; $k$ and $h$ count Walsh minus signs in the first- and second-observer groups. The binomial coefficients count equivalent sign choices within each group.
Only $(m+1)(l+1)$ terms are needed for one class and $\binom{n+3}{3}$ for all classes. This is a symmetry reduction of the established criterion, not an enumeration of new inequalities.

\subsection{Exclusion of unbiased weak--projective sharing}\label{sec:nogo}
We first apply Proposition~\ref{prop:local} to the four-party weak--projective family with unbiased first-layer settings. At $p=1/2$ and $T=0$, Walsh summation gives
\begin{samepage}
\begin{equation}
 \Lambda_0=\begin{cases}
 1,&0\leq G\leq\sqrt2-1,\\
 (3+6G^2-G^4)/4,&\sqrt2-1<G\leq1,
 \end{cases}.
 \label{eq:w0}
\end{equation}
Here $\Lambda_0$ is the complete Bell-locality parameter of the all-first distribution at the stated fixed axes. The all-second parameter is\par
\end{samepage}
\begin{equation}
 \Lambda_4=\frac{3q^4+\frac32q^2-\frac1{16}}4,
 \qquad q=\frac{1+\sqrt{1-G^2}}2.
 \label{eq:w4}
\end{equation}
Here $\Lambda_4$ is the corresponding all-second parameter, and $q$ is the attenuation factor at $p=1/2$. Their bounds test distributions, without deciding whether the source state is entangled.
Nonlocality of the first endpoint requires $G>\sqrt2-1$. Then $q<q_*=[1+\sqrt{2\sqrt2-2}]/2$. Since Eq.~\eqref{eq:w4} is increasing in $q$,
\begin{equation}
 \Lambda_4<\frac{3q_*^4+\frac32q_*^2-\frac1{16}}4
 \simeq0.9505<1.
 \label{eq:nogo}
\end{equation}
The all-second distribution is therefore local whenever the all-first distribution is nonlocal, and Proposition~\ref{prop:local} excludes complete sharing at $T=0$. The exclusion extends to every phase.

\begin{proposition}\label{prop:nogo}
For $n=4$, $p=1/2$, and the weak--projective family with aligned orthogonal equatorial axes, $\min_l\Lambda_l\leq1$ for every $G\in[0,1]$ and every total phase $T$. No source visibility $v\leq1$ therefore gives complete sharing.
\end{proposition}
\emph{Proof sketch.} Two facts reduce the continuous phase to finitely many exact checks. (i) For a homogeneous class with amplitudes $(a,b)$, $\Lambda$ is nondecreasing in $a$ and in $b$ at fixed $T$. Reducing one amplitude by a factor $\eta\in[0,1]$ is a local stochastic relabeling of that setting's outcome; each relabeling permutes the Walsh coefficients and changes some signs, and mixing cannot increase their $\ell^1$ norm. (ii) The maximum over $T$ equals $\max_{\boldsymbol\epsilon}|\sum_{r=0}^4\epsilon_rz_r|$ over $32$ sign strings, with $z_r=\binom4r(a+ib)^{4-r}(a-ib)^r/16$. For $G\leq5/13$, monotonicity bounds the all-first class by its value at $(5/13,1)$, whose phase maximum is exactly $1$. For $G\geq5/13$, one has $q\leq25/26$, and the all-second class is bounded by its value at $(1/2,25/26)$, whose phase maximum is $\simeq0.9722$. Every $(G,T)$ thus leaves one endpoint class local. \hfill$\square$

At $G=0$ the five values are $(1,1,1,1,71/64)$, so the supremum of $\min_l\Lambda_l$ over the family is exactly $1$ and is not exceeded. Figure~S2 of the Supplemental Material shows both endpoint parameters at $T=0$ and their maxima over $T$. The proposition still fixes four sites, aligned orthogonal axes, and one projective setting in the first layer. Equal-strength unbiased measurements at $G=0.8$ already give four-party MABK sharing at its reference phase, with common normalized value $1.159$, and Sec.~\ref{sec:optimization} shows unbiased weak--projective MABK sharing for $n\geq16$. Bias is consequently not a general prerequisite for multipartite sharing.

\begin{figure*}[t]
\includegraphics[width=.98\textwidth]{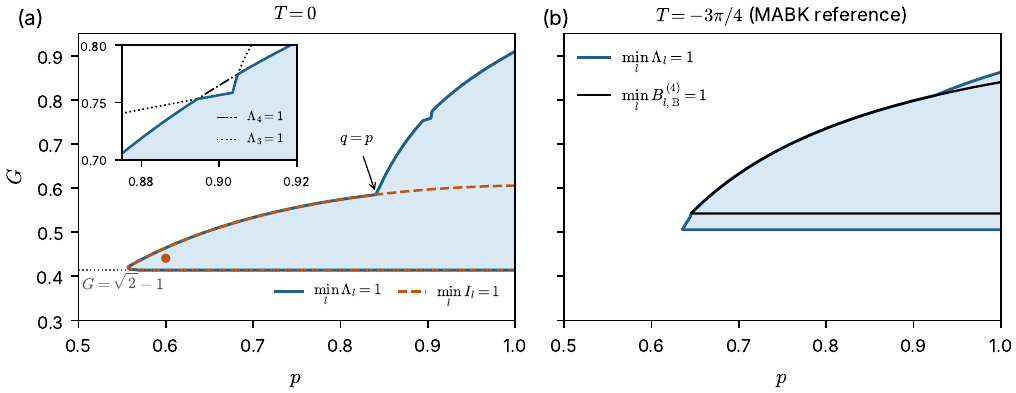}
\caption{Complete sharing and Bell-inequality detection for four-party weak--projective measurements. In both panels the shaded region has $\min_l\Lambda_l>1$ (solid blue boundary), computed from all five classes. (a) $T=0$. The dashed curve bounds the region detected by the common inequality $I$ [Eq.~\eqref{eq:tailored}]; the dot marks $(p,G)=(0.60,0.441)$. The dotted line $G=\sqrt2-1$ is the all-first necessary bound, reached for $p\geq0.567$; the arrow marks the kink $q=p$ of the class-$4$ boundary. Inset: the notch near $p\simeq0.90$, where the class-$3$ boundary $\Lambda_3=1$ (dotted) lies below the class-$4$ boundary $\Lambda_4=1$ (dash-dotted). The Mermin polynomial, equal to $-B^{(4)}_{l,\mathrm B}$ at these axes, detects complete sharing only for $p>0.932$ and is not shown. (b) MABK reference phase $T=-3\pi/4$. The black curve bounds the analytic MABK interval [Eq.~\eqref{eq:interval}]. Boundaries are level sets of exact expressions evaluated on fine grids.}
\label{fig:gap}
\end{figure*}

\subsection{Detection gaps at fixed axes}\label{sec:gap}
With biased first-layer settings, complete sharing does occur in the same family. Figure~\ref{fig:gap} compares the complete-sharing region $\min_l\Lambda_l>1$ of Proposition~\ref{prop:local} with the regions detected by single Bell inequalities. At $T=0$, Eq.~\eqref{eq:ww_binomial} gives a nontrivial numerical onset near $(p,G)=(0.5566,0.4202)$, where classes $l=2,3$ are active. The real-part Mermin polynomial at the same axes detects complete sharing only for $p\gtrsim0.9325$; for example, $p=0.95$, $G\simeq0.6889$ gives $\min_l B_{l,\mathrm M}^{(4)}\simeq1.016$. Every Mermin class is included in this minimization; the difference product in Eq.~\eqref{eq:mermin_value} prevents a general endpoint reduction. Because $B_{l,\mathrm B}^{(4)}=-B_{l,\mathrm M}^{(4)}$ at $T=0$, the four-party MABK value has the same magnitude and hence the same onset at these axes. At $T=0$ both polynomials therefore miss complete sharing for every $p$ between $0.5566$ and $0.9325$. The onset is a numerical location of the observed boundary, not a proof that no other sharing branch exists below it.

The gap is not a consequence of allowing each observer class its own WW\.{Z}B inequality. One fixed member of the family,
\begin{equation}
 I_l=\frac14\left[3E_l(1111)-E_l(0000)
             -\sum_{|\boldsymbol x|=2}E_l(\boldsymbol x)\right]\leq1,
 \label{eq:tailored}
\end{equation}
detects almost the whole region. A bit string such as $1111$ specifies the four settings, and the sum contains the six strings with two setting-$1$ entries. All $2^8=256$ deterministic assignments give $I=\pm1$, so the local bound is exactly $1$ (Supplemental Material). Numerically, the region detected by $I$ coincides with the complete-sharing region for $p<0.8409$ [dashed curve in Fig.~\ref{fig:gap}(a)], and $I_l=\Lambda_l$ for all five classes at the onset, so this single inequality is optimal there. At the marked point $(p,G)=(0.60,0.441)$, rational bounds in the Supplemental Material certify $I_l>1.024$ for all $l$, i.e., a violation by all 16 observer combinations, whereas the all-first Mermin value is $(1+6G^2+G^4)/4\simeq0.5512$.

The boundary of the complete-sharing region has three further features. Each $\Lambda_l$ is a sum of absolute values of polynomials in $(p,G,q)$, hence piecewise algebraic in $(p,G)$; the boundary therefore bends where a Walsh coefficient changes sign or where the minimizing class switches. (i) Lower boundary: $\Lambda_0$ does not depend on $p$, so Eq.~\eqref{eq:w0} holds for every $p$ and $G=\sqrt2-1$ is a necessary lower bound. It is the actual lower boundary for $p\geq0.5670$; closer to the onset the classes $l=1,2$ raise the boundary above this line. (ii) Upper boundary: it is set by the all-second class $l=4$ and has a kink at $q=p$ ($p\simeq0.8409$, $G\simeq0.5853$), where the Walsh coefficients of weights $1$ and $3$ of that class, proportional to $p^2-q^2$, change sign. Below the kink $\Lambda_4$ has the sign pattern of the facet $I$; above it $\Lambda_4>I_4$ and the region extends beyond the dashed curve. (iii) Notch: for $0.8944<p<0.9048$ the class-$3$ boundary lies below that of class $4$. At $q=pG$ ($p\simeq0.9035$, $G\simeq0.7585$) a class-$3$ coefficient proportional to $pG-q$ changes sign, its boundary rises steeply, and class $4$ limits the region again. These kinks are features of the exact boundary rather than numerical artifacts; the Supplemental Material lists the class-resolved values.

Figure~\ref{fig:gap}(b) repeats the comparison at the MABK reference phase $T=-3\pi/4$. There Eq.~\eqref{eq:mabk_ref} reduces to $B_{l,\mathrm B}^{(4)}=2^{-5/2}(1+G)^{4-l}(1+p\sqrt{1-G^2})^l$, whose sharing interval [Eq.~\eqref{eq:interval}, Sec.~\ref{sec:optimization}] is close to the complete-sharing region. The numerical onset is $p\simeq0.6355$, compared with the analytic MABK threshold $0.6453$; the necessary lower bound set by the $p$-independent $\Lambda_0$ moves from $c_4\simeq0.5422$ to $G\simeq0.5056$ and is reached for $p\gtrsim0.64$; and the upper boundaries separate only for $p\gtrsim0.92$. The large detection gap is therefore a property of the phase $T=0$, whereas MABK at its reference phase is nearly optimal for these distributions.

\section{Strength allocation for MABK sharing}\label{sec:optimization}
\subsection{Even-party sharing intervals and the role of size}
At the retained MABK phase $T=-\phi_n$, Eq.~\eqref{eq:mabk_ref} applies. For odd $n$ the difference term has sign $(-1)^{(n-1)/2}$ and the full class minimum is needed. For even $n$ it vanishes. Define the amplitude sums
\begin{equation}
 A=G_1+G_2,\qquad D=q_1+q_2=1+pF_1+(1-p)F_2.
 \label{eq:factors}
\end{equation}
Here $A$ is the sum of first-observer strengths and $D$ is the sum of second-observer effective amplitudes. We obtain
\begin{equation}
 R_n\equiv\min_lB_{l,\mathrm B}^{(n)}
 =2^{-(n+1)/2}[\min\{A,D\}]^n,
 \qquad n\text{ even}.
 \label{eq:common}
\end{equation}
Here $R_n$ is the smallest normalized MABK parameter over all observer combinations. Thus $R_n>1$ means a shared MABK violation in every class.
The endpoint reduction follows because each class value is a geometric interpolation between two positive endpoint values; it is an identity for this Bell inequality and phase, not an assumption about intermediate observers.

For weak--projective measurements, $A=1+G$, $D=1+p\sqrt{1-G^2}$. Define $c_n=2^{(n+1)/(2n)}-1$. The necessary and sufficient interval for simultaneous violations of this MABK polynomial is
\begin{equation}
 c_n<G<\sqrt{1-(c_n/p)^2},\qquad
 p>p_{\mathrm{crit},\mathrm B}^{(n)}=\frac{c_n}{\sqrt{1-c_n^2}}.
 \label{eq:interval}
\end{equation}
Here $c_n$ is the all-first strength threshold, and $p_{\mathrm{crit},\mathrm B}^{(n)}$ is the infimum of the setting-$0$ probabilities with a nonempty interval; at $p=p_{\mathrm{crit},\mathrm B}^{(n)}$ the interval is empty, so sharing requires the strict inequality.
These are Bell inequality thresholds at fixed axes, not nonlocality boundaries under arbitrary measurements. The common value is maximized at the unique balance $G=p\sqrt{1-G^2}$:
\begin{equation}
\begin{aligned}
 G_*^{\mathrm{wp}}&=\frac{p}{\sqrt{1+p^2}},\\
 R_{n,*}^{\mathrm{wp}}(p)&=
 2^{-(n+1)/2}\left(1+\frac{p}{\sqrt{1+p^2}}\right)^n.
\end{aligned}
 \label{eq:wp_opt}
\end{equation}
The superscript $\mathrm{wp}$ labels the weak--projective family, and the star denotes its maximum of the minimum MABK value at fixed $p$.
Every observer class has this value at the optimum.

The threshold decreases with even $n$, since $c_n$ decreases and $c/\sqrt{1-c^2}$ increases with $c$. Its limit is
\begin{equation}
 \lim_{n\to\infty}p_{\mathrm{crit},\mathrm B}^{(n)}
 =\frac{\sqrt2-1}{\sqrt{2\sqrt2-2}}\simeq0.4551.
 \label{eq:p_limit}
\end{equation}
All curves $R_{n,*}^{\mathrm{wp}}(p)$ pass through $(p_\infty,2^{-1/2})$, with $p_\infty$ the limit in Eq.~\eqref{eq:p_limit}: there $G_*^{\mathrm{wp}}=\sqrt2-1$, so the per-site factor $(1+G_*^{\mathrm{wp}})/\sqrt2$ equals $1$. For $p>p_\infty$ this factor exceeds $1$ and $R_{n,*}^{\mathrm{wp}}$ grows geometrically with $n$, which explains the limit [Fig.~\ref{fig:opt}(a)]. At $p=1/2$, Eq.~\eqref{eq:wp_opt} becomes $(1+1/\sqrt5)^n/2^{(n+1)/2}$. It is below $1$ at $n=14$ and above $1$ at $n=16$; its logarithm is strictly increasing in $n$. Hence even-party weak--projective MABK sharing is possible without bias for every even $n\geq16$ at these directions. This change of behavior is incompatible with an unrestricted claim that biased selection is necessary.

For the equal-strength unbiased family, put $r=(1+\sqrt{1-G^2})/2$. For either parity,
\begin{equation}
 \min_l B_{l,\mathrm B}^{(n)}=2^{(n-1)/2}[\min\{G,r\}]^n.
 \label{eq:equal}
\end{equation}
Here $r$ is the common second-observer attenuation in the equal-strength unbiased family. The minimum compares the first- and second-observer amplitudes for this MABK phase.
The optimum is $G=r=0.8$. With $a_n=2^{(1-n)/(2n)}$, its sharing interval is $a_n<G<\sqrt{1-(2a_n-1)^2}$, nonempty for $n\geq3$. Here $a_n$ is the all-first strength threshold. Thus three-party complete sharing in this reference is consistent with Ref.~\cite{PhysRevA.105.052221}; four-party failure of the real-part Mermin Bell inequality does not contradict MABK sharing.

For odd $n$ the difference product in Eq.~\eqref{eq:mabk_ref} does not vanish and no endpoint reduction is available, but the exact class minimum is straightforward to evaluate. In the weak--projective family the numerical MABK thresholds are $p\simeq0.7236$ for $n=3$ and $p\simeq0.6025$ for $n=5$. For $n=3$, the complete criterion maximized over $G$ and the total phase gives a threshold within $10^{-4}$ of this MABK value. The two numbers refer to separately optimized phases, so they do not compare two tests on the same distributions.

\subsection{Unique optimum with two weak settings}
For any fixed $0<p<1$, maximizing Eq.~\eqref{eq:common} reduces to maximizing $\min\{A,D\}$. The solution has an exact one-parameter characterization, independent of even $n$.

\begin{proposition}\label{prop:opt}
In the aligned-axis L\"uders family at fixed MABK reference phase and fixed $p$, the common even-party MABK value has a unique strength optimum. It is interior and satisfies
\begin{equation}
 G_1+G_2=1+pF_1+(1-p)F_2,\qquad
 \frac{pG_1}{F_1}=\frac{(1-p)G_2}{F_2}.
 \label{eq:ww_conditions}
\end{equation}
The first equation balances the limiting all-first and all-second MABK values; the second fixes how the total strength is allocated between settings.
Equivalently,
\begin{equation}
 G_1=\frac{\lambda}{\sqrt{p^2+\lambda^2}},\quad
 G_2=\frac{\lambda}{\sqrt{(1-p)^2+\lambda^2}},\quad \lambda>0.
 \label{eq:lambda}
\end{equation}
The positive auxiliary parameter $\lambda$ labels candidate strength pairs; the balance equation selects its unique optimal value.
The balance equation has one and only one positive root. For every fixed $0<p<1$, its common value strictly exceeds the weak--projective optimum in Eq.~\eqref{eq:wp_opt}.
\end{proposition}
\emph{Proof sketch.} For a fixed sum $A=C$, the quantity $D$ is strictly concave in $G_1$, and its unique maximum is interior for $0<C<2$. Its stationarity condition is the second equation in Eq.~\eqref{eq:ww_conditions}. Along Eq.~\eqref{eq:lambda}, $A$ increases strictly from $0$ to $2$, while $D$ decreases strictly from $2$ to $1$. Their unique crossing maximizes the smaller factor. Strict concavity excludes other allocations at the same sum. \hfill$\square$

\begin{figure*}[t]
\includegraphics[width=.98\textwidth]{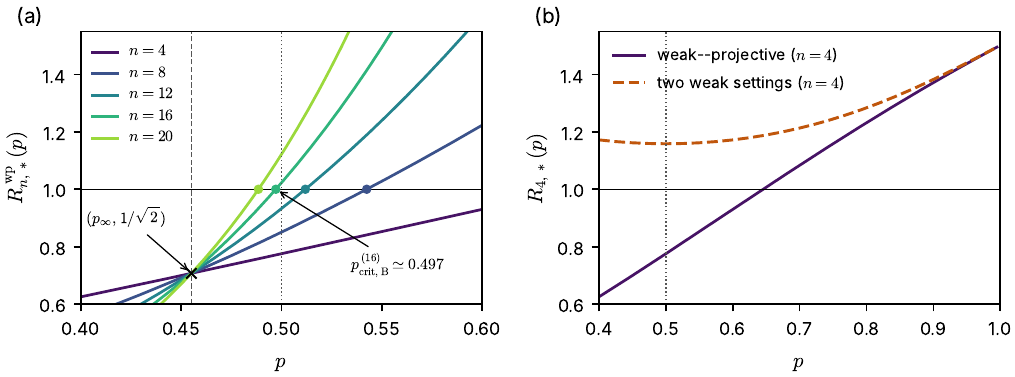}
\caption{Even-party MABK optimization at the reference phase $T=-\phi_n$. (a) Optimized weak--projective common value $R_{n,*}^{\mathrm{wp}}(p)$ [Eq.~\eqref{eq:wp_opt}] for $n=4,8,\ldots,20$ near $p=1/2$. Dots mark $p_{\mathrm{crit},\mathrm B}^{(n)}$, where the curves cross the local bound; for $n=4$ the crossing lies at $0.645$, outside the plotted range, and for $n\geq16$ it lies below $p=1/2$ (dotted line). All curves meet at $(p_\infty,1/\sqrt2)$ (cross), with $p_\infty\simeq0.4551$ from Eq.~\eqref{eq:p_limit} (dashed line). (b) Four-party optimum over the full range of $p$ for weak--projective measurements (solid, same color as $n=4$ in (a)) and two independently weak settings (dashed). The dashed curve is exact; it follows from the unique root in Proposition~\ref{prop:opt}, and the optimal strengths are independent of even $n$.}
\label{fig:opt}
\end{figure*}

For $p>1/2$, the more frequently selected setting is weaker, $G_1<G_2$. At $p=0.85$ the optimum is $(0.6743,0.9818)$ and $R_{4,*}^{\mathrm{ww}}\simeq1.330$, compared with $R_{4,*}^{\mathrm{wp}}\simeq1.303$; the relative gain is $2.08\%$. At $p=0.90$ the corresponding values are $1.383$ and $1.372$. The strict improvement holds for every fixed $0<p<1$: introducing $t=F_2$ near the weak--projective optimum and preserving $A=D$ gives
\begin{equation}
 \left.\frac{d(G_1+G_2)}{dt}\right|_{t=0}
 =\frac{1-p}{1+p^2}>0.
 \label{eq:derivative}
\end{equation}
The quality gain is first order in $t$, whereas the lost strength $1-G_2$ is second order. The balance equation reads $u+w=1$ with $u=(\lambda-p^2)/\sqrt{\lambda^2+p^2}$ and $w=[\lambda-(1-p)^2]/\sqrt{\lambda^2+(1-p)^2}$, both strictly increasing in $\lambda$, so its root $\lambda_*$ is unique and easy to evaluate. It admits no expression in radicals for general $p$ (Supplemental Material). At $p=1/2$ one has $\lambda_*=2/3$ and $G_1=G_2=4/5$, and the balanced sum is $C_*(p)=8/5+(288/625)(p-1/2)^2+O[(p-1/2)^4]$. As $p\to1^-$, $(G_1,G_2)\to(1/\sqrt2,1)$ and both optima approach $2^{-(n+1)/2}(1+1/\sqrt2)^n$. At $p=1$ the missing setting cannot be sampled; the limit is not an operational two-setting experiment. Figure~\ref{fig:opt} summarizes the size and strength dependence.

Site-dependent strengths and biases do not require a new optimization principle for this even-party Bell inequality. For $A_j=G_{j,0}+G_{j,1}$ and $D_j=1+p_j\sqrt{1-G_{j,0}^2}+(1-p_j)\sqrt{1-G_{j,1}^2}$,
\begin{equation}
 \min_{\boldsymbol\chi}B_{\boldsymbol\chi,\mathrm B}^{(n)}
 =2^{-(n+1)/2}\prod_j\min\{A_j,D_j\}.
 \label{eq:hetero}
\end{equation}
Here $\chi_j$ independently selects the first or second observer at site $j$. Each factor is the smaller of that site's early- and late-observer amplitude sums.
With fixed $p_j$ and no cross-site resource constraint, each site optimizes independently. Identical biases consequently admit identical optimal strengths without loss in this specified family. These strength optima do not assert optimality over other axes, states, or instruments.

\section{Robustness to source white noise}\label{sec:noise}
\subsection{Werner-type source noise}
For the source in Eq.~\eqref{eq:noise}, each tensor product of effective outcome observables has zero trace. Consequently,
\begin{equation}
\begin{aligned}
 E_l(\boldsymbol x;v)&=vE_l(\boldsymbol x),\\
 B_{l,X}(v)&=vB_{l,X},\qquad I_l(v)=vI_l,\\
 \Lambda_l(v)&=v\Lambda_l,\qquad R_n(v)=vR_n.
\end{aligned}
 \label{eq:noise_scaling}
\end{equation}
This scaling applies to both Mermin and MABK, including odd $n$, and to every observer class. The local bound remains $1$. A positive common violation requires $v\min_lB_{l,X}>1$, while Proposition~\ref{prop:local} gives the complete distribution criterion $v\min_l\Lambda_l>1$. Thus
\begin{equation}
 v_{\mathrm{crit},X}=\frac1{\min_l B_{l,X}},\qquad
 v_{\mathrm{crit},\Lambda}=\frac1{\min_l \Lambda_l}.
 \label{eq:visibility}
\end{equation}
Here $v_{\mathrm{crit},X}$ is the critical visibility for a shared violation of the chosen Bell inequality, whereas $v_{\mathrm{crit},\Lambda}$ is the boundary for Bell nonlocality of all selected distributions in this model. Both concern Bell locality, not a separability threshold.
These thresholds apply when the corresponding denominators exceed $1$. If a denominator is at or below $1$, no physical $v\leq1$ produces a strict common violation of that test. Noise tolerances of trusted GHZ entanglement witnesses~\cite{TothGuhne2005} concern entanglement certification and cannot substitute for these Bell-sharing thresholds. White noise cannot activate sharing excluded at $v=1$, including the fixed-family unbiased result of Sec.~\ref{sec:nogo}. This model describes global depolarization of the source, not loss or an arbitrary noisy transmission channel.

The corresponding GHZ fidelity is $v+(1-v)2^{-n}$; it should not be confused with $v$ or with the quality factors $F_i$.

\begin{figure*}[!t]
\includegraphics[width=.98\textwidth]{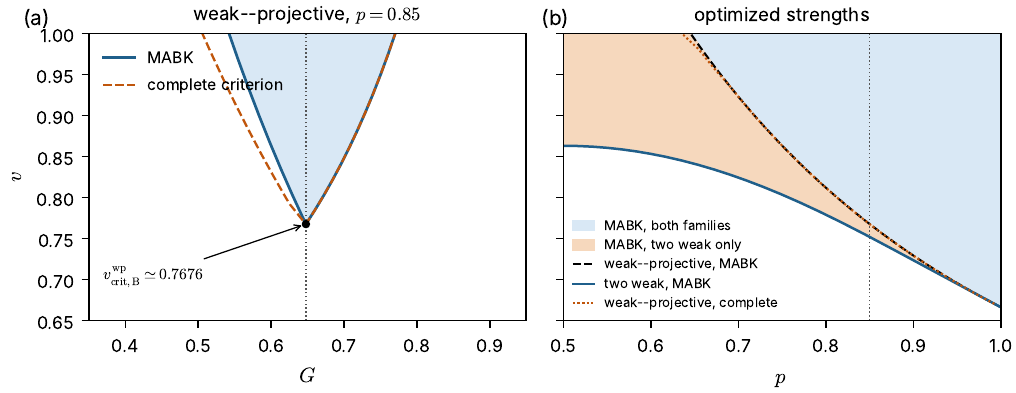}
\caption{Source white noise for four-party MABK sharing at the reference phase $T=-3\pi/4$; both panels share the visibility axis. (a) Weak--projective family at $p=0.85$. The shaded region violates MABK in all classes [Eq.~\eqref{eq:noisy_interval}]; the dashed curve bounds the complete-criterion region $v\min_l\Lambda_l>1$, which extends only toward smaller $G$. Both open at $v\simeq0.7676$ and $G=G_*^{\mathrm{wp}}$ (dotted line), which is independent of $v$. (b) Optimized strengths. Complete MABK sharing holds for both families above the dashed curve [Eq.~\eqref{eq:noisy_wp_vcrit}] and, with the same MABK inequality, for two weak settings only between the solid [Eq.~\eqref{eq:noisy_ww_vcrit}] and dashed curves. The dotted curve is the numerical complete-criterion threshold of the weak--projective family at the same phase; at $p=0.85$ the two families are separated in complete-sharing capability throughout the window (Proposition~\ref{prop:separation}). The vertical line marks the slice shown in (a); $p=1$ is only a limiting reference.}
\label{fig:werner}
\end{figure*}

\begin{table*}[!t]
\caption{Four-party Bell values and source-noise thresholds with normalized fully local bound $1$. The common value is the minimum over all 16 observer combinations at $v=1$, and $v_{\rm crit}$ is its reciprocal for the listed parameters. Strict shared violation requires $v>v_{\rm crit}$. Second-observer settings are equiprobable. Mermin and $I$ use $T=0$; MABK uses $T=-3\pi/4$. Rows with different phases or instrument families compare protocols. The rows marked ``Bell maximum'' optimize strengths at the listed $p$ within the stated family; the explicit $I$ construction is not claimed optimal. Entries are rounded to four significant figures.}
\label{tab:comparison}
\begin{ruledtabular}
\begin{tabular}{lcccc}
Bell test and strength choice & $p$ & $(G_1,G_2)$ & Common value & $v_{\rm crit}$\\
\hline
Mermin, weak--projective Bell maximum & 0.95 & $(0.6889,1)$ & 1.016 & 0.9842\\
$I$, explicit common construction & 0.60 & $(0.441,1)$ & 1.024 & 0.9763\\
MABK, equal-strength unbiased & 0.50 & $(0.8,0.8)$ & 1.159 & 0.8632\\
MABK, weak--projective Bell maximum & 0.85 & $(0.6476,1)$ & 1.303 & 0.7676\\
MABK, two-weak Bell maximum & 0.85 & $(0.6743,0.9818)$ & 1.330 & 0.7519\\
\end{tabular}
\end{ruledtabular}
\end{table*}

\subsection{Visibility-dependent sharing intervals}
For even-party MABK at the reference phase, Eq.~\eqref{eq:common} becomes
\begin{equation}
 R_n(v)=v2^{-(n+1)/2}[\min\{A,D\}]^n.
 \label{eq:noisy_common}
\end{equation}
Here $R_n(v)$ is the minimum MABK parameter for source visibility $v$, with the same local bound $1$ as for the pure source.
In the weak--projective family define
\begin{equation}
 c_n(v)=2^{(n+1)/(2n)}v^{-1/n}-1,\qquad v>0.
 \label{eq:noisy_c}
\end{equation}
The dimensionless quantity $c_n(v)$ is the visibility-dependent strength threshold; $c_n(1)=c_n$.
When $0<c_n(v)<1$, the exact MABK-sharing interval is
\begin{equation}
\begin{aligned}
 c_n(v)&<G<\sqrt{1-[c_n(v)/p]^2},\\
 p&>p_{\mathrm{crit},\mathrm B}^{(n)}(v)
   =\frac{c_n(v)}{\sqrt{1-c_n(v)^2}}.
\end{aligned}
 \label{eq:noisy_interval}
\end{equation}
The lower and upper limits respectively enforce violations by the all-first and all-second classes; the probability threshold makes those limits compatible.
The interval is empty if $c_n(v)\geq1$ or the probability condition cannot be met with $p<1$. Increasing white noise raises the lower strength boundary, lowers the upper boundary, and increases the required setting-probability threshold. Equivalently, at fixed $p$ it is nonempty precisely when
\begin{equation}
 v>v_{\mathrm{crit},\mathrm B}^{\mathrm{wp}}(n,p)
 =\frac{2^{(n+1)/2}}{[1+p/\sqrt{1+p^2}]^n}.
 \label{eq:noisy_wp_vcrit}
\end{equation}
This is the infimum of the source visibilities that permit a shared MABK violation after optimizing $G$ within the weak--projective family at fixed $n,p$; at equality there is no strict violation.

For any fixed $v>0$, maximizing the common Bell value is unaffected by the overall factor $v$. Thus Eq.~\eqref{eq:wp_opt} and Proposition~\ref{prop:opt} give exactly the same optimal strengths as for the pure source. If $C_*(p)=G_1^*+G_2^*$ is the balanced two-weak factor, its critical visibility is
\begin{equation}
 v_{\mathrm{crit},\mathrm B}^{\mathrm{ww}}(n,p)
 =\frac{2^{(n+1)/2}}{C_*(p)^n}
 <v_{\mathrm{crit},\mathrm B}^{\mathrm{wp}}(n,p).
 \label{eq:noisy_ww_vcrit}
\end{equation}
The superscript $\mathrm{ww}$ labels two weak settings, and $C_*(p)$ is their balanced optimal strength sum. The comparison concerns the same fixed MABK inequality and axes.
The strict inequality holds at every fixed $0<p<1$. A threshold at or above $1$ is outside the strict-sharing regime. At $v=0$ all values vanish and strength optima are degenerate.

For $n=4$, $p=0.85$, these thresholds are $0.7676$ and $0.7519$. At $v=0.76$ the optimized common values are $R_{4,*}^{\mathrm{wp}}(v)\simeq0.9901$ and $R_{4,*}^{\mathrm{ww}}(v)\simeq1.011$, so two weak settings permit complete MABK sharing although no weak--projective strength does. The separation persists for the complete criterion.

\begin{proposition}\label{prop:separation}
Let $n=4$, $p=17/20$, and $T=-3\pi/4$. Then $\max_{G\in[0,1]}\min_l\Lambda_l=R_{4,*}^{\mathrm{wp}}$ in the weak--projective family. Consequently, for
\begin{equation}
 \frac1{R_{4,*}^{\mathrm{ww}}}<v\leq\frac1{R_{4,*}^{\mathrm{wp}}},
 \label{eq:separation_window}
\end{equation}
where $1/R_{4,*}^{\mathrm{ww}}\simeq0.7519$ and $1/R_{4,*}^{\mathrm{wp}}\simeq0.7676$, the two-weak strengths of Proposition~\ref{prop:opt} give a violation of the MABK inequality by all 16 combinations, whereas for every $G\in[0,1]$ the weak--projective family has at least one Bell-local combination.
\end{proposition}
\emph{Proof sketch.} At $G=G_*^{\mathrm{wp}}$ every MABK class value equals $R_{4,*}^{\mathrm{wp}}$, which bounds every $\Lambda_l$ from below. For the upper bound we split the strength interval into three parts. For $G\leq16/25$, the monotonicity used in Proposition~\ref{prop:nogo} gives $\Lambda_0\leq\Lambda_0(16/25)\simeq1.298<R_{4,*}^{\mathrm{wp}}$. For $16/25\leq G\leq G_*^{\mathrm{wp}}$, the phases of the local factors $G\pm i$ and $p\pm iq$ stay within a total of $0.693<\pi/4$ of their ideal values; every Walsh coefficient therefore keeps the sign it has in the ideal case, where MABK attains $\Lambda$. Hence $\Lambda_1=B^{(4)}_{1,\mathrm B}$, which increases up to $R_{4,*}^{\mathrm{wp}}$ at $G_*^{\mathrm{wp}}$. For $G\geq G_*^{\mathrm{wp}}$, the same sign argument gives $\Lambda_4(G_*^{\mathrm{wp}})=R_{4,*}^{\mathrm{wp}}$, and $q$ decreases with $G$, so monotonicity gives $\Lambda_4\leq R_{4,*}^{\mathrm{wp}}$. Proposition~\ref{prop:local} and Eq.~\eqref{eq:noisy_ww_vcrit} complete the proof. \hfill$\square$

At $p=0.85$ the whole MABK window is thus a separation in complete-sharing capability, not a feature of one Bell inequality. Away from this slice we have only numerical information. At the reference phase, the complete-criterion threshold of the weak--projective family, $v^{\mathrm{wp}}_{\mathrm{crit},\Lambda}(p)=[\max_G\min_l\Lambda_l]^{-1}$, lies within $10^{-3}$ of Eq.~\eqref{eq:noisy_wp_vcrit} on our sampling grid for $0.7\leq p<1$, but it falls below Eq.~\eqref{eq:noisy_wp_vcrit} for smaller $p$ [dotted curve in Fig.~\ref{fig:werner}(b)]. For example, at $p=0.65$, $v=0.99$, and $G=0.513$ all five classes are nonlocal, although no weak--projective strength violates MABK in all classes. Varying the total phase can lower it further; at $p=0.65$ a scan over 49 phases gives $0.9515$, compared with $0.9854$ at the reference phase. Outside the proven slice, the region between Eqs.~\eqref{eq:noisy_wp_vcrit} and \eqref{eq:noisy_ww_vcrit} therefore marks complete MABK sharing with two weak settings only. Additional formulas for the equal-strength reference and the size dependence are given in the Supplemental Material.

\subsection{Comparison of Bell values and critical visibilities}
Table~\ref{tab:comparison} collects representative four-party protocols. The common value is the minimum Bell parameter over all observer combinations at $v=1$. For each listed protocol, the critical visibility is the reciprocal of that value, with its setting probability, strengths, and reference phase held fixed. Strict shared violation requires $v>v_{\rm crit}$. The equal-strength unbiased MABK protocol shows that the setting bias required by the weak--projective family is a restriction of that family. At the same $p=0.85$ and MABK reference phase, the unique two-weak optimum increases the common Bell value from $1.303$ to $1.330$ and decreases the critical visibility from $0.7676$ to $0.7519$.

\section{Conclusion}\label{sec:conclusion}
Sequential multipartite Bell nonlocality depends on both measurement disturbance and the Bell inequality used to detect it. For aligned equatorial GHZ distributions, uniform proper-subset marginals make the established full-correlation criterion complete for Bell locality of each selected distribution. At $T=0$ one fixed WW\.{Z}B inequality is violated by all 16 four-party combinations from the numerically located onset $p\simeq0.557$, whereas the real-part Mermin polynomial, whose value equals that of MABK up to a sign on these distributions, needs $p>0.932$. At the MABK reference phase the same comparison shows only a small gap. With equal setting probabilities, complete four-party sharing in the weak--projective family is excluded analytically for every total phase.

At the MABK reference phase, even-party factorization gives exact shared-violation intervals and a unique pair of optimal weak strengths, including independent site calibration. The required bias decreases with system size, and equal setting probabilities already suffice for every even $n\geq16$ in the weak--projective family. These conclusions specify how system size and the allowed instruments determine the role of setting bias.

Source white noise scales all Bell parameters linearly, preserving the optimal strengths at positive visibility while narrowing the shared-violation intervals. Two weak settings lower the critical visibility; at $p=0.85$ they achieve complete sharing throughout the MABK window, in which every weak--projective strength provably leaves some combination Bell local. All nonlocality claims exclude fully local hidden-variable models. Genuine multipartite nonlocality~\cite{Svetlichny1987,Bancal2013}, secret-key generation, and randomness expansion require additional protocol-specific tests.

\begin{acknowledgments}
This work was supported by the National Natural Science Foundation of China (Grant Nos. 12464064 and 12165020), the Major Science and Technology Project of Yunnan Province (Grant No. 202502AD080015), and the Yunnan Fundamental Research Project (Grant No. 202401AT070448). L.-J. Wang acknowledges support from the Xing Dian Talent Program (Grant No. C619300A090). W.-L. Qiao appreciates support from the Postgraduate Research Innovation Fund Project of Yunnan University (Grant No. KC-252511703). An AI tool (Claude Opus 5.5, Anthropic) was used for language editing and for checking derivations and numerical code; details are given in the Supplemental Material.
\end{acknowledgments}
\section*{Data availability}
The data that support the findings of this article are contained in the article and its Supplemental Material. The code used to generate the figures and numerical results is openly available at Zenodo~\cite{Code2026}.
\FloatBarrier
\bibliography{references}
\end{document}


\title{Supplemental Material for\texorpdfstring{\\}{ }Bell-inequality detection gaps and optimal weak measurements in multipartite nonlocality sharing}
\author{Wen-Long Qiao}
\affiliation{School of Physics and Astronomy and Yunnan Key Laboratory for Quantum Information, Yunnan University, Kunming 650500, China}
\author{Jiang-Zhen Guo}
\affiliation{School of Physics and Astronomy and Yunnan Key Laboratory for Quantum Information, Yunnan University, Kunming 650500, China}
\author{Li-Wen Bai}
\affiliation{School of Physics and Electronic Information, Yunnan Normal University, Kunming 650500, China}
\author{Tian-Xi Xu}
\affiliation{School of Physics and Astronomy and Yunnan Key Laboratory for Quantum Information, Yunnan University, Kunming 650500, China}
\author{Qing Chen}\email{chenqing@ynu.edu.cn}
\affiliation{School of Physics and Astronomy and Yunnan Key Laboratory for Quantum Information, Yunnan University, Kunming 650500, China}
\author{Liu-Jun Wang}\email{ljwangq@ynu.edu.cn}
\affiliation{School of Physics and Astronomy and Yunnan Key Laboratory for Quantum Information, Yunnan University, Kunming 650500, China}
\maketitle
\renewcommand{\baselinestretch}{1.08}\selectfont
\raggedbottom
\postdisplaypenalty=10000
\clubpenalty=10000
This Supplemental Material derives the sequential instruments and Bell expressions, the complete Bell-locality criterion, the optimal even-party MABK strengths, and the source-noise thresholds used in the main text. The notation follows the main text: $l$ counts second-sequence observers, each homogeneous class represents $\binom nl$ combinations, and all Bell parameters have fully local bound $1$. Both settings of each second observer remain equiprobable. Numerical procedures are stated alongside the boundary results that require them. An AI tool (Claude Opus 5.5, Anthropic) was used at the authors' request to check derivations and numerical code, to edit the language, and to suggest proof strategies, including the monotonicity argument of Lemma~\ref{lem:mono} and the slice argument for Proposition~4 of the main text. Its output was checked by the exact rational certificates given in this Supplemental Material and by an independent numerical evaluation: starting from explicit Kraus operators and the GHZ density matrix, it reproduces the closed-form values of $\Lambda_l$ and of the MABK and Mermin parameters to within $10^{-13}$.

\section{Sequential instruments and conditional distributions}\label{sec:instrument}
For a fixed observer combination, the fully local model has the form
\begin{equation}
 P^{\boldsymbol\chi}(\boldsymbol a|\boldsymbol x)
 =\int d\xi\,\mu_{\mathrm h}(\xi)
   \prod_{j=1}^{n}P_{j,\chi_j}(a_j|x_j,\xi).
 \label{eq:s_local_model}
\end{equation}
Here $\chi_j=1,2$ selects the earlier or later observer at site $j$, $a_j=\pm1$ is its outcome, and $x_j=0,1$ its setting. The shared classical variable $\xi$ has a nonnegative normalized density $\mu_{\mathrm h}$ independent of the inputs; each normalized local response depends only on its own setting and $\xi$. Bell nonlocality means that this representation is impossible for the specified conditional distribution. The test is applied separately to each $\boldsymbol\chi$, rather than to separability of a density matrix. The class index $l$ counts entries with $\chi_j=2$.

The Greenberger--Horne--Zeilinger (GHZ) state is $|\mathrm{GHZ}_n\rangle=(|0\rangle^{\otimes n}+|1\rangle^{\otimes n})/\sqrt2$, with $n\geq2$. Each site contains two sequential observers. Settings are independent of the source and other sites, and there is no classical feed-forward, outcome postselection, or communication between sites during a trial. The second observer measures the transmitted qubit along the same orthogonal equatorial axes as the first and chooses the two settings with equal probability. Earlier settings and outcomes are averaged whenever a second observer is selected. The state change is fixed by the square-root instrument specified below.

The actual source state includes a global white-noise fraction:
\begin{equation}
 \rho_v=v|\mathrm{GHZ}_n\rangle\langle\mathrm{GHZ}_n|+(1-v)\frac{I_{2^n}}{2^n},
 \qquad 0\leq v\leq1.
 \label{eq:s_source}
\end{equation}
Here $\rho_v$ is the source density operator, $v$ its GHZ mixing weight, and $I_{2^n}$ the identity on the $n$-qubit Hilbert space. The term $(1-v)I_{2^n}/2^n$ is global white noise.
We use ``Werner-type'' to denote the explicitly defined GHZ--white-noise mixture in Eq.~\eqref{eq:s_source}. Quantities without an explicit visibility argument denote the pure-component values at $v=1$. The instrument and its effective observables are independent of $v$. Section~\ref{sec:s_noise} gives the exact noisy Bell values, sharing intervals, and critical source visibilities.

For an ideal Pauli observable $M$, write $\Pi_\pm=(I\pm M)/2$. A binary square-root L\"uders measurement~\cite{Lueders2006} of strength $g$ has effects and Kraus operators
\begin{equation}
 E_{a}=\frac{I+agM}{2},\qquad
 K_a=\sqrt{\frac{1+ag}{2}}\Pi_+
      +\sqrt{\frac{1-ag}{2}}\Pi_-,\qquad a=\pm1.
 \label{eq:s_kraus}
\end{equation}
The positive operators $E_a=K_a^\dagger K_a$, with $\sum_aE_a=I$, form a positive-operator-valued measure (POVM). They give outcome probabilities $\operatorname{Tr}(\rho E_a)$, while $K_a$ specifies the outcome-conditioned state change. The operators $\Pi_\pm$ project onto the $\pm1$ eigenspaces of $M$, and $g$ is the measurement strength.
Consequently $\sum_a aE_a=gM$, while the nonselective channel is
\begin{equation}
\begin{aligned}
 \sum_aK_a\rho K_a^\dagger
 &=\Pi_+\rho\Pi_++\Pi_-\rho\Pi_-
  +\sqrt{1-g^2}(\Pi_+\rho\Pi_-+\Pi_-\rho\Pi_+)\\
 &=\frac{1+F}{2}\rho+\frac{1-F}{2}M\rho M,
 \qquad F=\sqrt{1-g^2}.
\end{aligned}
 \label{eq:s_channel}
\end{equation}
This channel averages both outcomes. It preserves diagonal populations in the $M$ basis and multiplies transverse coherences by $F$; it is unital, meaning that it preserves the identity operator.
The factor $F$ quantifies retained transverse coherence. Its relation $F=\sqrt{1-g^2}$ follows from the chosen square-root realization; it does not apply to every instrument with the same POVM effects.

With setting-$0$ probability $p$ and setting-$1$ probability $1-p$, the averaged channel is
\begin{equation}
\begin{gathered}
 \mathcal E_j(\rho)=\alpha\rho+\beta M_{j,0}\rho M_{j,0}
                         +\gamma M_{j,1}\rho M_{j,1},\\
 \alpha=\frac{1+pF_1+(1-p)F_2}{2},\qquad
 \beta=\frac{p(1-F_1)}2,\qquad
 \gamma=\frac{(1-p)(1-F_2)}2.
\end{gathered}
 \label{eq:s_averaged}
\end{equation}
Here $\alpha,\beta,\gamma$ are nonnegative mixture weights for the identity action and the two axis-conjugation actions in this channel representation. They describe state evolution, rather than Bell-inequality coefficients.
The coefficients sum to $1$. For orthogonal axes, $M_{j,0}M_{j,1}M_{j,0}=-M_{j,1}$ and its counterpart with $0,1$ interchanged. Therefore
\begin{equation}
 \mathcal E_j^*(M_{j,0})=(\alpha+\beta-\gamma)M_{j,0}=q_1M_{j,0},\qquad
 \mathcal E_j^*(M_{j,1})=(\alpha-\beta+\gamma)M_{j,1}=q_2M_{j,1}.
 \label{eq:s_dual}
\end{equation}
The star denotes the Heisenberg dual channel, defined by $\operatorname{Tr}[\rho\mathcal E_j^*(M)]=\operatorname{Tr}[\mathcal E_j(\rho)M]$. Its action gives the effective second-observer amplitudes $q_1,q_2$.
The attenuation factors are
\begin{equation}
 q_1=p+(1-p)F_2,\qquad q_2=1-p+pF_1.
 \label{eq:s_q}
\end{equation}
Here $q_1,q_2$ scale the mean outcomes of the two later settings after averaging the earlier measurement. They are not setting-selection probabilities.
The first observers' effective observables are $G_1M_{j,0}$ and $G_2M_{j,1}$. Second-observer projective effects $(I+aM_{j,x})/2$ become $(I+aq_{x+1}M_{j,x})/2$ under the unital dual channel. All actual outcomes are still $\pm1$.

The equal-strength unbiased family has $G_1=G_2=G$ and $p=1/2$, giving $q_1=q_2=r=(1+\sqrt{1-G^2})/2$. The weak--projective family has $G_1=G$, $G_2=1$, giving $(q_1,q_2)=(p,q)$, $q=1-p+p\sqrt{1-G^2}$. We use \textit{biased selection} for $p\ne1/2$, without implying a biased outcome distribution.

For any selected observer combination, set $(s_j,t_j)=(G_1,G_2)$ at first-observer sites and $(q_1,q_2)$ at second-observer sites. The ideal axes satisfy
\begin{equation}
 M_{j,0}=e^{-i\theta_j}|0\rangle\langle1|+e^{i\theta_j}|1\rangle\langle0|,
 \qquad
 M_{j,1}=-ie^{-i\theta_j}|0\rangle\langle1|+ie^{i\theta_j}|1\rangle\langle0|.
 \label{eq:s_axes}
\end{equation}
Here $\theta_j$ is the azimuth of the setting-$0$ axis; setting $1$ is rotated by $\pi/2$. The operators $|0\rangle\langle1|$ and $|1\rangle\langle0|$ exchange the two computational-basis states.
Tensoring their effective versions and taking the GHZ expectation gives
\begin{equation}
 E^{\boldsymbol\chi}(\boldsymbol x)=
 \Rea\left[e^{iT}i^{|\boldsymbol x|}\right]
 \prod_j s_j^{1-x_j}t_j^{x_j},\qquad T=\sum_j\theta_j.
 \label{eq:s_corr}
\end{equation}
Here $E^{\boldsymbol\chi}(\boldsymbol x)$ is the conditional mean of the product of the $n$ selected outcomes, $|\boldsymbol x|=\sum_jx_j$, and $\Rea$ takes the real part. The factors $s_j,t_j$ are the two effective amplitudes of the selected observer at site $j$.
Any nonempty proper subset of equatorial operators flips only some computational-basis bits. Its expectation in the two-component GHZ state is zero. Expanding the joint probability in outcome moments therefore gives
\begin{equation}
 P^{\boldsymbol\chi}(\boldsymbol a|\boldsymbol x)
 =2^{-n}\left[1+E^{\boldsymbol\chi}(\boldsymbol x)\prod_ja_j\right].
 \label{eq:s_prob}
\end{equation}
Here $P^{\boldsymbol\chi}$ is an outcome probability distribution at fixed inputs. The factor $2^{-n}$ normalizes the distribution; the full outcome product supplies its only nonuniform term.
Uniform lower-order marginals are essential for the full-distribution locality result in Sec.~\ref{sec:ww}. This calculation averages unwanted earlier records without conditioning on them. A Bell test on the selected observers' inputs has the usual fully local bound, even though the first input at a second-observer site has influenced the transmitted system before being averaged.

\section{Mermin and MABK Bell expressions}\label{sec:bell}
When evaluating Bell operators on the initial source state, $A_{j,x}$ denotes the effective observable $\widetilde M_{j,x}^{(\chi_j)}$ of the selected observer; the fully local bounds are obtained separately from the actual binary outputs. We first use the real-part Mermin polynomial in the convention of the main text,
\begin{equation}
 \mathcal M_n=\frac12\left[\bigotimes_j(A_{j,0}+iA_{j,1})
                       +\bigotimes_j(A_{j,0}-iA_{j,1})\right].
 \label{eq:s_mermin}
\end{equation}
Here $\mathcal M_n$ is the Hermitian Bell operator representing the real-part Mermin polynomial. The $A_{j,x}$ are the selected quantum outcome observables; the local bound is obtained independently by replacing them with deterministic outcomes $\pm1$.
For deterministic outputs $A_{j,x}=\pm1$, each local factor has modulus $\sqrt2$ and phase an odd multiple of $\pi/4$. If $n$ is even its product can have real part $2^{n/2}$; if $n$ is odd the largest real part is $2^{(n-1)/2}$. Both values are attainable, proving the two local bounds
\begin{equation}
 C_{n,\mathrm M}=\begin{cases}2^{(n-1)/2},&n\text{ odd},\\2^{n/2},&n\text{ even}.\end{cases}
 \label{eq:s_mermin_bound}
\end{equation}
Here $C_{n,\mathrm M}$ is the largest absolute Mermin value allowed by fully local responses. Dividing the quantum expectation by this number defines the normalized Bell parameter $B_{l,\mathrm M}^{(n)}$.
The real GHZ state and the $X/Y$ axes give the positive ideal value $2^{n-1}$. An imaginary-part convention is related by appropriate local phase changes; no relative $i$ in the state is required when the state, axes, and polynomial are chosen consistently.

For $A_{j,0}=s_j\sigma_x$, $A_{j,1}=t_j\sigma_y$,
\begin{equation}
 A_{j,0}+iA_{j,1}=(s_j+t_j)|0\rangle\langle1|
                         +(s_j-t_j)|1\rangle\langle0|.
 \label{eq:s_ladder}
\end{equation}
This identity expresses each local factor as the sum of two basis-flip operators. Its coefficients are effective outcome amplitudes.
The two GHZ components are interchanged with coefficients $P_\pm=\prod_j(s_j\pm t_j)$. Thus
\begin{equation}
 \left\langle\bigotimes_j(A_{j,0}+iA_{j,1})\right\rangle
 =\frac{P_++P_-}{2},\qquad
 B_{l,\mathrm M}^{(n)}=
 \frac{(G_1+G_2)^{n-l}(q_1+q_2)^l
       +(G_1-G_2)^{n-l}(q_1-q_2)^l}{2C_{n,\mathrm M}}.
 \label{eq:s_mermin_general}
\end{equation}
Here $P_\pm=\prod_j(s_j\pm t_j)$ are algebraic amplitude products, and $B_{l,\mathrm M}^{(n)}$ is a normalized Mermin Bell parameter. The symbols $P_\pm$ in this operator calculation do not denote outcome probabilities.
The sharing condition is $\min_l|B_{l,\mathrm M}^{(n)}|>1$ over \textit{all} $l$. The difference term can change sign with the parities of $n-l$ and $l$ and cannot generally be discarded.

\begin{figure}[t]
\includegraphics[width=.96\textwidth]{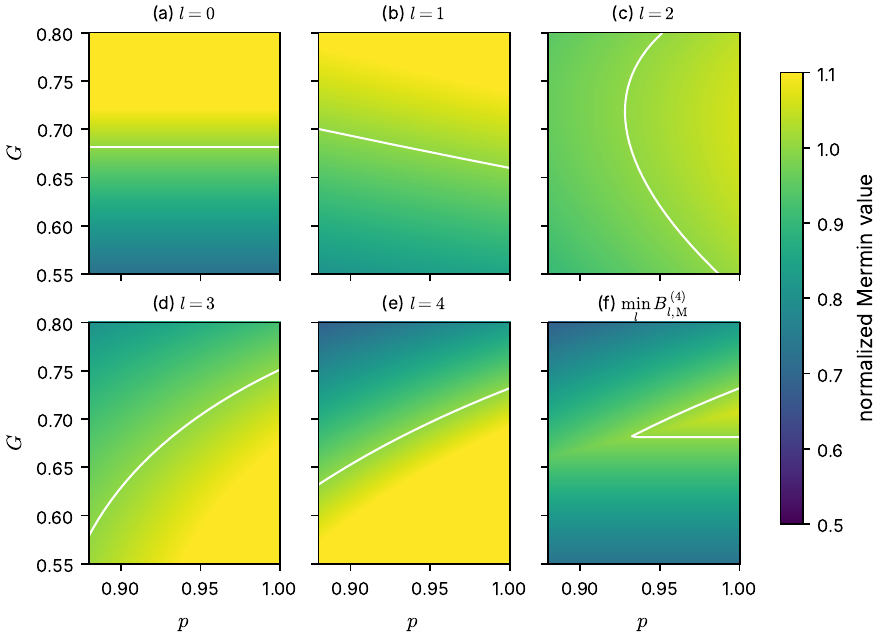}
\caption{Normalized four-party Mermin Bell parameters in the weak--projective family at $T=0$. Panels (a)--(e) give classes $l=0,1,2,3,4$; panel (f) gives their pointwise minimum. Each boundary line is the level $B=1$. The sixth panel is computed from all five classes, not from just the endpoints. Two-dimensional maps expose the narrow common region without surface occlusion.}
\label{fig:s_mermin}
\end{figure}

For clarity, let $H_l=4B_{l,\mathrm M}^{(4)}$ denote the unnormalized polynomial only in the following expansion. Two arbitrary weak strengths give
\begin{equation}
\begin{aligned}
 H_0&=G_1^4+6G_1^2G_2^2+G_2^4,\\
 H_1&=G_1^3q_1+3G_1^2G_2q_2+3G_1G_2^2q_1+G_2^3q_2,\\
 H_2&=(G_1^2+G_2^2)(q_1^2+q_2^2)+4G_1G_2q_1q_2,\\
 H_3&=G_1q_1^3+3G_1q_1q_2^2+3G_2q_1^2q_2+G_2q_2^3,\\
 H_4&=q_1^4+6q_1^2q_2^2+q_2^4.
\end{aligned}\label{eq:s_mermin_five}
\end{equation}
Here $H_l=4B_{l,\mathrm M}^{(4)}$ is the unnormalized four-party Mermin value, whose fully local bound is $4$. The five values correspond to all classes $l=0,\ldots,4$.
In the weak--projective family this becomes
\begin{equation}
\begin{aligned}
 H_0&=G^4+6G^2+1,\\
 H_1&=pG^3+3qG^2+3pG+q,\\
 H_2&=(1+G^2)(p^2+q^2)+4Gpq,\\
 H_3&=Gp(p^2+3q^2)+q(3p^2+q^2),\\
 H_4&=p^4+6p^2q^2+q^4.
\end{aligned}\label{eq:s_wp_five}
\end{equation}
The multiplicities are $1,4,6,4,1$, so these five classes cover every one of the 16 combinations. Their lower envelope is used in Fig.~\ref{fig:s_mermin}; the normalization in the plot is $H_l/4$.

Numerical maximization over $G\in[0,1]$ and root finding in $p$ locate the onset near $p=0.93248$. At $p=0.95$, $G\simeq0.688936$ gives common normalized value $1.016089$, or $4.064357$ in the unnormalized convention. In the limit $p\to1^-$ the latter tends to $3\sqrt2$ at $G\to1/\sqrt2$. These onset and optimum values are numerical results for this family; the criterion $\min_lH_l>4$ itself is exact.

The unbiased weak--projective member has $p=1/2$ and $q\leq1$, so $H_4\leq41/16<4$. The equal-strength unbiased family instead gives $H_l=8G^{4-l}r^l$. Violations by the two endpoints would require $G>2^{-1/4}$ and $G<\sqrt{1-(2^{3/4}-1)^2}$, respectively. Their incompatibility proves failure of this Mermin Bell inequality in that second family. Neither Bell inequality failure alone proves distribution locality.

For the MABK Bell polynomial, a normalized recursion fixes the phase convention and permits a common treatment of even and odd numbers of sites.
The normalized MABK operator is initialized by $\mathcal B_1=A_{1,0}$, $\mathcal B'_1=A_{1,1}$ and obeys
\begin{equation}
\begin{aligned}
 \mathcal B_n&=\frac12[\mathcal B_{n-1}\otimes(A_{n,0}+A_{n,1})
                     +\mathcal B'_{n-1}\otimes(A_{n,0}-A_{n,1})],\\
 \mathcal B'_n&=\frac12[\mathcal B'_{n-1}\otimes(A_{n,0}+A_{n,1})
                     -\mathcal B_{n-1}\otimes(A_{n,0}-A_{n,1})].
\end{aligned}\label{eq:s_rec}
\end{equation}
Here $\mathcal B_n$ is the normalized MABK Bell operator and the prime exchanges the two setting labels at every site. Its expectation is compared with the fully local bound $1$.
For deterministic outputs, the last pair is equal or opposite, reducing the expression to $\pm\mathcal B_{n-1}$ or $\pm\mathcal B'_{n-1}$. Induction and convexity give the local bound $1$. Let $\mathcal C_n=\mathcal B_n+i\mathcal B'_n$. Combining the two recursions yields
\begin{equation}
 \mathcal C_n=\frac{1-i}{2}\mathcal C_{n-1}\otimes(A_{n,0}+iA_{n,1})
 =2^{-(n-1)/2}e^{-i\phi_n}\bigotimes_j(A_{j,0}+iA_{j,1}),
 \quad \phi_n=\frac{(n-1)\pi}{4}.
 \label{eq:s_complex}
\end{equation}
The auxiliary operator $\mathcal C_n$ combines the two real recursions; $\phi_n=(n-1)\pi/4$ is the corresponding reference phase. The physical Bell operator is its Hermitian real part.
Taking the Hermitian real part gives
\begin{equation}
 \mathcal B_n=2^{-(n-1)/2}\Rea\left[e^{-i\phi_n}
                  \bigotimes_j(A_{j,0}+iA_{j,1})\right].
 \label{eq:s_product}
\end{equation}
The imaginary unit $i$ combines two real recursions; the final Bell operator and its expectation are Hermitian and real.

For the effective observables along Eq.~\eqref{eq:s_axes},
\begin{equation}
 s_jM_{j,0}+it_jM_{j,1}=
 (s_j+t_j)e^{-i\theta_j}|0\rangle\langle1|
 +(s_j-t_j)e^{i\theta_j}|1\rangle\langle0|.
 \label{eq:s_phase_local}
\end{equation}
With $P_\pm=\prod_j(s_j\pm t_j)$, tensor multiplication therefore gives
\begin{equation}
 \left\langle\bigotimes_j(s_jM_{j,0}+it_jM_{j,1})\right\rangle
 =\frac12(P_+e^{-iT}+P_-e^{iT}).
 \label{eq:s_phase_expect}
\end{equation}
Here $P_\pm$ collect the two GHZ basis-flip amplitudes. The phase factors track the total azimuth $T$ of the chosen measurement directions.
Substitution into Eq.~\eqref{eq:s_product} gives the general-phase value
\begin{equation}
 B_{\boldsymbol\chi,\mathrm B}^{(n)}(T)
 =2^{-(n+1)/2}[P_+\cos(T+\phi_n)+P_-\cos(T-\phi_n)].
 \label{eq:s_phase_general}
\end{equation}
For undisturbed projective measurements, $P_+=2^n$ and $P_-=0$, so the ideal maximum is $2^{(n-1)/2}$ at $T=-\phi_n$. The strength analysis retains that phase and makes no claim of optimizing it after attenuation. At $T=0$ the two cosines in Eq.~\eqref{eq:s_phase_general} are both equal to $\cos\phi_n$. For even $n$, $\phi_n$ is an odd multiple of $\pi/4$ and $|\cos\phi_n|=1/\sqrt2$, so $B^{(n)}_{\boldsymbol\chi,\mathrm B}(0)=\pm2^{-(n+2)/2}(P_++P_-)=\pm B^{(n)}_{\boldsymbol\chi,\mathrm M}$ by Eq.~\eqref{eq:s_mermin_general}. For $n=4$ the sign is negative. This is an equality of normalized expectation values on the present distributions, for which the correlators with an odd number of setting-$1$ entries vanish at $T=0$; the two Bell polynomials themselves have different coefficients.

For homogeneous strengths, $P_\pm(l)=(G_1\pm G_2)^{n-l}(q_1\pm q_2)^l$. At the reference phase,
\begin{equation}
 B_{l,\mathrm B}^{(n)}=2^{-(n+1)/2}
 \left[P_+(l)+\cos\frac{(n-1)\pi}{2}P_-(l)\right].
 \label{eq:s_all_n}
\end{equation}
Thus
\begin{equation}
\begin{aligned}
 B_{l,\mathrm B}^{(n)}&=2^{-(n+1)/2}(G_1+G_2)^{n-l}(q_1+q_2)^l,
 &&n\text{ even},\\
 B_{l,\mathrm B}^{(n)}&=2^{-(n+1)/2}\left[(G_1+G_2)^{n-l}(q_1+q_2)^l
 +(-1)^{(n-1)/2}(G_1-G_2)^{n-l}(q_1-q_2)^l\right],
 &&n\text{ odd}.
\end{aligned}\label{eq:s_parity}
\end{equation}
The second term is positive in coefficient for $n=4k+1$ and negative for $n=4k+3$; its products can have either sign. This is why an odd-party expression cannot be compared to a real-part Mermin expression without also transforming phases, labels, and their associated strengths. For odd $n$ we use the exact finite condition $\min_l|B_{l,\mathrm B}^{(n)}|>1$, without invoking an endpoint theorem. In the weak--projective family, maximizing this minimum over $G$ on a grid of 4000 points and locating the crossing in $p$ gives thresholds $p\simeq0.7236$ for $n=3$ and $p\simeq0.6025$ for $n=5$. For $n=3$, the complete criterion of Sec.~\ref{sec:ww}, maximized over $G$ and the total phase, yields $p\simeq0.7237$. The two thresholds refer to separately optimized phases and are not a same-axis comparison. At $T=0$, for instance, the recursive MABK expectation vanishes for $n=3$ because $\phi_3=\pi/2$, whereas $p=3/4$, $G=3/5$ gives $(\Lambda_0,\ldots,\Lambda_3)=(1.008,1.020,1.023,1.02375)$.

The weak--projective expressions follow by $G_1=G$, $G_2=1$, $(q_1,q_2)=(p,q)$. For equal-strength unbiased measurements $P_-=0$ at every class, for either parity, and
\begin{equation}
 B_{l,\mathrm B}^{(n)}=2^{(n-1)/2}G^{n-l}r^l,
 \quad r=\frac{1+\sqrt{1-G^2}}2.
 \label{eq:s_equal}
\end{equation}
Here $r$ is the common later-observer attenuation for equal strengths and equal earlier setting probabilities. The expression is a Bell parameter with fully local bound $1$.
The maximum of $\min_lB_{l,\mathrm B}^{(n)}$ over $G$ is attained at $G=r=4/5$. The interval $a_n<G<\sqrt{1-(2a_n-1)^2}$ with $a_n=2^{(1-n)/(2n)}$ is nonempty precisely for integer $n\geq3$. To see this, the endpoint balance has maximum $(4/5)^n2^{(n-1)/2}$; it is below $1$ at $n=2$, above $1$ at $n=3$, and increases thereafter.

For comparison with an unnormalized convention, multiplying $B_{l,\mathrm B}^{(n)}$ by $\nu_n=2^{(n-1)/2}$ for odd $n$ or $\nu_n=2^{n/2}$ for even $n$ gives local bound $\nu_n$. In particular, the even-party factor $2^{-(n+1)/2}$ becomes $1/\sqrt2$. This conversion is not used to define a second family of Bell parameters in the main text.

\section{Complete Bell locality and four-party sharing}\label{sec:ww}
For deterministic local outputs $o_j(0),o_j(1)\in\{\pm1\}$, define $\epsilon_j=o_j(0)$ and $s_j$ by $o_j(1)=\epsilon_j(-1)^{s_j}$. Their full-correlation vertex is
\begin{equation}
 E(\boldsymbol x)=\epsilon(-1)^{\boldsymbol s\cdot\boldsymbol x},
 \qquad \epsilon=\prod_j\epsilon_j.
 \label{eq:s_vertex}
\end{equation}
Here $o_j(x)$ are deterministic local responses, $\epsilon_j=o_j(0)$, and the binary index $s_j$ records whether the two responses have equal or opposite signs. Their product $\epsilon$ is the overall sign of the vertex.
For each observer class, define
\begin{equation}
 f_l(\boldsymbol t)=2^{-n}\sum_{\boldsymbol x}
       (-1)^{\boldsymbol t\cdot\boldsymbol x}E_l(\boldsymbol x),
 \qquad \Lambda_l=\sum_{\boldsymbol t}|f_l(\boldsymbol t)|.
 \label{eq:s_locality_parameter}
\end{equation}
Here $\boldsymbol t\in\{0,1\}^n$ is a Walsh index, $f_l$ its real transform coefficient, and $\Lambda_l$ a dimensionless scalar computed from full correlators. This nonlinear parameter summarizes a family of Bell inequalities; it is not a Hermitian entanglement-witness operator.
For a deterministic vertex the transform is $\epsilon\delta_{\boldsymbol t,\boldsymbol s}$, where the Kronecker delta is $1$ for $\boldsymbol t=\boldsymbol s$ and $0$ otherwise. Their convex hull is the unit $\ell_1$ ball, the set of real vectors whose absolute components sum to at most $1$. This proves the full-correlator criterion $\sum_s|f(s)|\leq1$, equivalent to the complete family in Refs.~\cite{WernerWolf2001,ZukowskiBrukner2002}.

For an explicit sufficiency construction, suppose $\Lambda_l\leq1$. For each nonzero coefficient $f_l(\boldsymbol t)$, assign weight $|f_l(\boldsymbol t)|$ to the deterministic full-correlation vertex $\operatorname{sgn}[f_l(\boldsymbol t)](-1)^{\boldsymbol t\cdot\boldsymbol x}$ from Eq.~\eqref{eq:s_vertex}. Here $\operatorname{sgn}$ is the sign of a nonzero real number, and the vertex is realized by choosing the local response signs with that total product. The remaining weight $1-\Lambda_l$ is assigned to independent fair local outputs, whose full correlator is zero. The inverse Walsh transform shows that this normalized local mixture reproduces $E_l(\boldsymbol x)$. Thus the criterion constructs a local model rather than only bounding Bell expressions.

To obtain the whole distribution, multiply the outputs of any such local model by a uniform shared sign vector $\boldsymbol r$ satisfying $\prod_jr_j=1$. For a subset $S$,
\begin{equation}
 \mathbb E_{\boldsymbol r}\prod_{j\in S}r_j
 =\begin{cases}1,&S=\varnothing\text{ or }S=\{1,\ldots,n\},\\0,&\text{otherwise}.\end{cases}
 \label{eq:s_twirl}
\end{equation}
Here the expectation averages shared random sign vectors with total product $1$, and $S$ is a subset of the selected sites. This local randomization preserves the full correlator while erasing all nonempty proper-subset correlators.
Since binary-outcome distributions are uniquely determined by all their moments, this construction reproduces Eq.~\eqref{eq:s_prob}. Conversely, any local full distribution has a local full-correlation projection. Thus $\Lambda_l>1$ is necessary and sufficient for nonlocality of that specific distribution. This assertion is neither a test of the underlying state's nonlocality under all measurements nor a simultaneous hidden-variable construction for all temporal records.

Equation~\eqref{eq:s_corr} implies
\begin{equation}
 f^{\boldsymbol\chi}(\boldsymbol s)=2^{-n}\Rea\left[
 e^{iT}\prod_j(s_j^{\rm eff}+i(-1)^{s_j}t_j^{\rm eff})\right],
 \label{eq:s_walsh_product}
\end{equation}
where $s_j^{\rm eff},t_j^{\rm eff}$ denote attenuation factors, to distinguish them from the binary Walsh index $s_j$. For $m=n-l$ identical first sites, let $k$ of their Walsh bits equal $1$; for $l$ identical second sites, let $h$ equal $1$. The binomial multiplicities then give
\begin{equation}
 \Lambda_l=2^{-n}\sum_{k=0}^{m}\sum_{h=0}^{l}\binom{m}{k}\binom{l}{h}
 \left|\Rea\left[e^{iT}(G_1+iG_2)^{m-k}(G_1-iG_2)^k
 (q_1+iq_2)^{l-h}(q_1-iq_2)^h\right]\right|.
 \label{eq:s_wbin}
\end{equation}
The total number of real-part terms over all classes is $\sum_{l=0}^n(n-l+1)(l+1)=\binom{n+3}{3}$. Caching the powers gives a polynomial-sized arithmetic calculation. This reduction exploits the present site symmetry; arbitrary site-dependent coefficients still have a product transform, but not these two binomial multiplicities.

For $n=4$, define $I=\sum_x\beta_xE(x)$ with $\beta_{1111}=3/4$, $\beta_x=-1/4$ for $|x|=0$ or $2$, and $\beta_x=0$ otherwise. At a deterministic vertex from Eq.~\eqref{eq:s_vertex}, with $r=|\boldsymbol s|$,
\begin{samepage}
\begin{equation}
 I=\frac{\epsilon}{4}\left[-1-K_2(r)+3(-1)^r\right],
 \qquad K_2(r)=\frac{(4-2r)^2-4}{2}.
 \label{eq:s_I_local}
\end{equation}
Here $I$ is the normalized value of the selected WW\.{Z}B Bell expression, $r=|\boldsymbol s|$ counts binary minus signs, and $K_2(r)$ is an auxiliary polynomial representing the sum of weight-two sign contributions. The bound follows from deterministic local outputs.\par
\end{samepage}
The bracket divided by $4$ is $+1$ for $r=2$ and $-1$ for $r=0,1,3,4$. Hence $|I|=1$ at every deterministic strategy, proving the local bound exactly. Equivalently, $I=\sum_sh(s)f(s)$, with $h(s)=+1$ for $|s|=2$ and $-1$ otherwise. It is one facet of the established full-correlation polytope. A facet is a boundary face of dimension one less than that polytope. No claim about a new input/output-relabeling equivalence class is needed or made.

For $T=0$, the weak--projective class value has the explicit polynomial
\begin{equation}
 I_l=\frac14\left[3q^l-G^{m}p^l+
 \sum_{r=\max(0,2-l)}^{\min(2,m)}
 \binom mr\binom l{2-r}G^{m-r}p^{l-2+r}q^{2-r}\right],\qquad m=4-l.
 \label{eq:s_I_classes}
\end{equation}
Here $I_l$ is the value of the same Bell inequality for a class with $l$ later observers, and $m=4-l$. The integer $r$ in the sum counts setting-$1$ factors in the first group; the binomial coefficients count their placements.
Here an empty product is $1$, including $0^0$ when a limiting endpoint is evaluated. The minus sign of two-setting-$1$ GHZ correlators at $T=0$ turns their contribution in $I$ positive.

The example $p=3/5$, $G=441/1000$ has an elementary rigorous certificate. Since $0.8975^2<1-G^2$, one has $F>0.8975$ and $q>0.9385$. Every $I_l$ in Eq.~\eqref{eq:s_I_classes} is increasing in $q$ for $l>0$. Replacing $q$ by the rational lower bound $0.9385$ gives, respectively,
\begin{equation}
 (I_0,I_1,I_2,I_3,I_4)>
 (1.0322657,1.0263503,1.0242343,1.0243328,1.0250554).
 \label{eq:s_rational_certificate}
\end{equation}
These are strict lower bounds on the five normalized Bell parameters. Since each exceeds $1$, the one chosen inequality is violated by all observer combinations.
For $l=0$ the value is independent of $q$ and strictly exceeds the rounded-down number shown. Thus each lower bound exceeds $1$ by more than $0.02423$. This is a sufficient sharing construction certified without relying on a numerical global optimizer. Direct evaluation gives $(I_0,\ldots,I_4)\simeq(1.032,1.026,1.024,1.024,1.025)$, the values quoted in the main text. At this point the chosen facet also attains $I_l=\Lambda_l$ for every class.

The nontrivial $T=0$ boundary is located by solving $\Lambda_2=\Lambda_3=1$ near $(.55656,.42016)$. It gives $p\simeq.5565658493$, $G\simeq.4201583098$; the other values are approximately $\Lambda_0=1.007009$, $\Lambda_1=1.002012$, and $\Lambda_4=1.001030$. This identifies a boundary point with active intermediate classes. It is not an analytic exclusion of every possible lower-$p$ branch.

For $T=-3\pi/4$, we sample $G\in[0,1]$ on 1601 points, refine each sampled local maximum of $\min_l\Lambda_l$, compare endpoints, and locate a crossing in $p$. The reported point is $p\simeq.6355060432$, $G\simeq.5058802590$, again with active classes $l=2,3$. This is a numerical boundary estimate, not an interval-arithmetic global certificate. At this phase the all-first parameter $\Lambda_0$ is again independent of $p$ and exceeds $1$ only for $G>0.505586$. This is a necessary lower bound, reached by the region in Fig.~1(b) of the main text for $p\gtrsim0.64$; the MABK interval instead starts at $c_4=0.542211$.

\textit{Boundary landmarks at $T=0$.}
For a homogeneous class the Walsh coefficients are real parts of products of $s\pm it$ factors, Eq.~\eqref{eq:s_walsh_product}. For the all-second class they are proportional to $\Rea[(p+iq)^{4-r}(p-iq)^r]$; the weight-$1$ and weight-$3$ coefficients are proportional to $p^2-q^2$ and change sign at $q=p$. On the upper boundary this occurs at $p\simeq0.84090$, $G\simeq0.58533$, the kink in Fig.~1(a). For $l=3$, the coefficient with first-site Walsh bit $0$ and one second-site bit $1$ is proportional to $\Rea[(G+i)(p+iq)]=pG-q$ and changes sign at $q=pG$, at $p\simeq0.90348$, $G\simeq0.75850$ on the class-$3$ boundary. Comparing the class-resolved boundaries shows that class $3$ limits the region for $0.8944<p<0.9048$, which produces the notch; elsewhere class $4$ limits the upper boundary. For $p<0.8409$ the sign pattern of $\Lambda_4$ on the boundary coincides with the facet $I$ of Eq.~\eqref{eq:s_I_local}, and the boundaries of $I$ and $\Lambda$ coincide numerically. The line $G=\sqrt2-1$ from $\Lambda_0$ is a necessary lower bound for every $p$; it is the actual lower boundary only for $p\geq0.56700$, where $\Lambda_1$ reaches $1$ on that line. Closer to the onset the classes $l=1,2$ limit the lower branch; for example, at $p=0.557$ one has $\Lambda_1=0.997861$ at $G=\sqrt2-1$ and $\Lambda_3=0.999869$ at $G=0.4215$. Each $\Lambda_l$ is a sum of absolute values of polynomials in $(p,G,q)$ and hence piecewise algebraic in $(p,G)$ after $q=1-p+p\sqrt{1-G^2}$ is substituted. The boundary of the common region bends where a Walsh coefficient changes sign or where the minimizing class switches. In the figures the region is drawn as the level set $\min_l\Lambda_l=1+10^{-9}$ on grids of $1251\times1101$ points, which avoids the plateau $\Lambda_0=1$ for $G\leq\sqrt2-1$.

Locality equivalence, the explicit Bell inequality construction, the fixed-axis unbiased exclusion below, and the even-party strength optimum have analytic proofs; the onset locations remain numerical estimates.

The same complete criterion gives an analytic exclusion of all-combination sharing for the unbiased four-party weak--projective family at fixed axes.
Set $n=4$, $T=0$, $p=1/2$, $G_1=G$, and $G_2=1$. For the all-first class, Walsh coefficients depend only on the Hamming weight $r$ of the transform index. The five numerators $16f_r$ are
\begin{equation}
 \left(G^4-6G^2+1,\ G^4-1,\ (G^2+1)^2,\ G^4-1,\ G^4-6G^2+1\right).
 \label{eq:s_w0_terms}
\end{equation}
Their multiplicities are $1,4,6,4,1$. On $0\leq G\leq1$, the middle odd-weight numerators are nonpositive and the weight-$2$ numerator positive. The remaining numerator changes sign only at $G=\sqrt2-1$. Summing absolute values gives
\begin{equation}
 \Lambda_0=\begin{cases}1,&0\leq G\leq\sqrt2-1,\\(3+6G^2-G^4)/4,&\sqrt2-1<G\leq1.\end{cases}
 \label{eq:s_w0_piece}
\end{equation}
For the all-second class write $a=1/2$, $b=q=(1+\sqrt{1-G^2})/2\in[1/2,1]$. Its transform has the same numerators with $G,1$ replaced by $a,b$. In this interval, $a^4-6a^2b^2+b^4<0$, $a^4-b^4\leq0$, and $(a^2+b^2)^2>0$. Therefore
\begin{equation}
 \Lambda_4=\frac{-a^4+6a^2b^2+3b^4}{4}
     =\frac{3q^4+\frac32q^2-\frac1{16}}4.
 \label{eq:s_w4_piece}
\end{equation}
If $\Lambda_0>1$ then $G>\sqrt2-1$, which forces
\begin{equation}
 q<q_*\equiv\frac{1+\sqrt{2\sqrt2-2}}2,\qquad
 \Lambda_4<\Lambda_4(q_*)\simeq0.9505257756<1.
 \label{eq:s_strict_nogo}
\end{equation}
Because $d\Lambda_4/dq=3q^3+3q/4>0$, the bound is strict. If $\Lambda_0\leq1$, the all-first distribution is local already. In either case complete sharing is impossible in this fixed family.

At $G=0$, the five values are $(1,1,1,1,71/64)$. Hence the closed-domain maximum of $\min_l\Lambda_l$ equals $1$, and continuity gives supremum $1$ when the endpoint is removed.

\textit{Arbitrary total phase.}
We now remove the restriction $T=0$, keeping four sites, $p=1/2$, aligned orthogonal axes, and $G_2=1$. For a homogeneous class with amplitudes $(a,b)$ at every site write
\begin{equation}
 z_r=\binom4r\frac{(a+ib)^{4-r}(a-ib)^r}{16},\qquad
 L(a,b;T)=\sum_{r=0}^4\left|\Rea\left(e^{iT}z_r\right)\right|,
 \label{eq:s_hom}
\end{equation}
which is $\Lambda_0$ for $(a,b)=(G,1)$ and $\Lambda_4$ for $(a,b)=(p,q)$ by Eq.~\eqref{eq:s_wbin}.

\begin{lemma}\label{lem:mono}
For fixed $T$, $L(a,b;T)$ is nondecreasing in each of $a\geq0$ and $b\geq0$.
\end{lemma}
\emph{Proof.} Flipping the outcome of setting $x$ at site $j$ multiplies $E(\boldsymbol x)$ by $(-1)^{x_j}$ or $-(-1)^{x_j}$; in the Walsh basis this maps $f(\boldsymbol s)$ to $\pm f(\boldsymbol s\oplus\boldsymbol e_j)$ and leaves $\sum_{\boldsymbol s}|f(\boldsymbol s)|$ unchanged. Applying the flip with probability $w$ multiplies the corresponding amplitude by $\eta=1-2w\in[0,1]$, and the transform becomes a convex combination of the original and the permuted one, whose $\ell^1$ norm cannot increase. Doing so at every site scales $a$ or $b$ by $\eta$. \hfill$\square$

\begin{figure}[t]
\includegraphics[width=.5\textwidth]{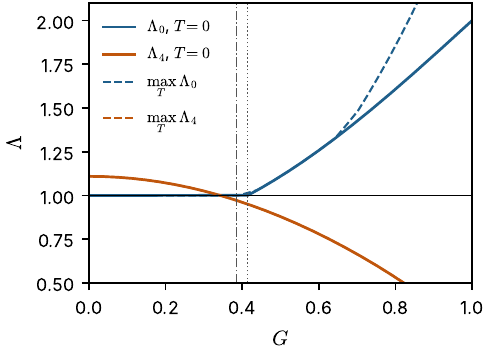}
\caption{Endpoint parameters of the unbiased four-party weak--projective family, $p=1/2$. Solid curves: $\Lambda_0$ and $\Lambda_4$ at $T=0$, Eqs.~\eqref{eq:s_w0_piece} and \eqref{eq:s_w4_piece}. Dashed curves: their maxima over the total phase, Eq.~\eqref{eq:s_phase_max}. The dotted and dash-dotted lines mark $G=\sqrt2-1$ and $G_0=5/13$. No $G$ makes both endpoints exceed $1$ for any $T$.}
\label{fig:s_unbiased}
\end{figure}

Since $\sum_r|\Rea(e^{iT}z_r)|=\max_{\boldsymbol\epsilon\in\{\pm1\}^5}\Rea(e^{iT}\sum_r\epsilon_rz_r)$, the maximum over the total phase is
\begin{equation}
 \max_TL(a,b;T)=\max_{\boldsymbol\epsilon\in\{\pm1\}^5}\left|\sum_{r=0}^4\epsilon_rz_r\right|,
 \label{eq:s_phase_max}
\end{equation}
which for rational $(a,b)$ is a finite set of exact rational comparisons after squaring. Choose $G_0=5/13$, so that $\sqrt{1-G_0^2}=12/13$ and $q(G_0)=25/26$ at $p=1/2$. For $G\leq G_0$ Lemma~\ref{lem:mono} gives $\Lambda_0\leq\max_TL(5/13,1;T)$, and Eq.~\eqref{eq:s_phase_max} yields exactly $1$. For $G\geq G_0$ one has $q\leq25/26$, so $\Lambda_4\leq\max_TL(1/2,25/26;T)$, whose square is $49343069689/52206766144$, giving $0.972187$. Therefore
\begin{equation}
 \max_{G\in[0,1],\,T\in\mathbb R}\ \min_{0\leq l\leq4}\Lambda_l\bigl(G,T;p=\tfrac12\bigr)=1,
 \label{eq:s_nogo_allT}
\end{equation}
with equality at $G=0$, which proves Proposition~2 of the main text. Figure~\ref{fig:s_unbiased} shows the two endpoint parameters at $T=0$ and their maxima over $T$. Allowing both settings to be weak changes the family; $p=1/2$, $G_1=G_2=.8$ supplies an unbiased MABK counterexample to any unrestricted bias-necessity claim.

\section{Optimal strengths for even-party MABK sharing}\label{sec:s_opt}
For even $n$, write $A=G_1+G_2$ and $D=1+pF_1+(1-p)F_2$. Equation~\eqref{eq:s_parity} gives
\begin{equation}
 B_{l,\mathrm B}^{(n)}=2^{-(n+1)/2}A^{n-l}D^l,
 \quad R_n=\min_lB_{l,\mathrm B}^{(n)}=2^{-(n+1)/2}[\min(A,D)]^n.
 \label{eq:s_geometric}
\end{equation}
Here $A$ and $D$ are the early- and late-observer amplitude sums, and $R_n$ is the smallest MABK parameter over all combinations. A value $R_n>1$ detects complete sharing with this one inequality.
For positive factors, each intermediate class is $(B_0)^{1-l/n}(B_n)^{l/n}$. It cannot be smaller than both endpoints. If a factor vanishes, the minimum formula still holds by continuity. This proves the reduction for every class.

In the weak--projective family, $A=1+G$ increases strictly and $D=1+p\sqrt{1-G^2}$ decreases strictly. Requiring both to exceed $2^{(n+1)/(2n)}$ yields, with $c_n=2^{(n+1)/(2n)}-1$,
\begin{equation}
 c_n<G<\sqrt{1-(c_n/p)^2}.
 \label{eq:s_interval}
\end{equation}
Here $c_n$ is the minimum weak-setting strength imposed by the all-first MABK violation. The interval is nonempty if and only if $p>c_n/\sqrt{1-c_n^2}$. Balancing the two factors gives
\begin{equation}
 G_*^{\rm wp}=\frac{p}{\sqrt{1+p^2}},\qquad
 R_{n,*}^{\rm wp}=2^{-(n+1)/2}\left(1+\frac{p}{\sqrt{1+p^2}}\right)^n.
 \label{eq:s_wp_opt}
\end{equation}
The superscript $\mathrm{wp}$ identifies the weak--projective family, and the star marks the strength maximum. This maximizes the common value within the entire closed strength interval for the fixed axes and instrument. It does not optimize a WW\.{Z}B value or arbitrary measurement directions.

As $n$ increases, $c_n$ decreases strictly and the probability threshold does likewise. Its limiting value is $(\sqrt2-1)/\sqrt{2\sqrt2-2}$. At $p=1/2$,
\begin{equation}
 \log R_{n,*}^{\rm wp}=n\log\left(\frac{1+1/\sqrt5}{\sqrt2}\right)-\frac12\log2.
 \label{eq:s_size}
\end{equation}
The coefficient of $n$ is positive. The two adjacent even cases $14$ and $16$ consequently establish that unbiased sharing occurs precisely for even $n\geq16$ within this Bell inequality configuration. This statement concerns equal \textit{setting} probabilities in the weak--projective family, not the equal-strength family.

For a fixed sum $G_1+G_2=C\in(0,2)$, define
\begin{samepage}
\begin{equation}
 D_C(G_1)=1+p\sqrt{1-G_1^2}+(1-p)\sqrt{1-(C-G_1)^2},
 \quad \max(0,C-1)\leq G_1\leq\min(1,C).
 \label{eq:s_concave}
\end{equation}
Here $C$ is a fixed total earlier strength and $D_C(G_1)$ is the resulting later amplitude sum when $G_2=C-G_1$. The displayed domain keeps both strengths in $[0,1]$.\par
\end{samepage}
At interior points,
\begin{equation}
 D_C'(G_1)=-\frac{pG_1}{F_1}+\frac{(1-p)G_2}{F_2},\qquad
 D_C''(G_1)=-\frac{p}{F_1^3}-\frac{1-p}{F_2^3}<0.
 \label{eq:s_derivatives}
\end{equation}
The primes denote derivatives with respect to $G_1$ at fixed $C$. Strict negativity of the second derivative establishes strict concavity of the later amplitude sum.
The derivative at the left endpoint is positive and at the right endpoint negative; for $C\geq1$ the appropriate one-sided derivative diverges with that sign. Thus the maximum for each fixed $C$ is unique and interior. Introduce the common positive multiplier
\begin{equation}
 \lambda=\frac{pG_1}{F_1}=\frac{(1-p)G_2}{F_2}.
 \label{eq:s_multiplier}
\end{equation}
The positive auxiliary parameter $\lambda$ is the common strength-allocation multiplier at the optimum for fixed $C$.
Then
\begin{equation}
\begin{aligned}
 G_1(\lambda)&=\frac{\lambda}{\sqrt{p^2+\lambda^2}},&
 F_1(\lambda)&=\frac{p}{\sqrt{p^2+\lambda^2}},\\
 G_2(\lambda)&=\frac{\lambda}{\sqrt{(1-p)^2+\lambda^2}},&
 F_2(\lambda)&=\frac{1-p}{\sqrt{(1-p)^2+\lambda^2}}.
\end{aligned}\label{eq:s_param}
\end{equation}
These formulas parameterize the two strengths and their retained-coherence factors using the same positive multiplier.
The resulting $A(\lambda)$ increases strictly from $0$ to $2$, while
\begin{equation}
 D(\lambda)=1+\frac{p^2}{\sqrt{p^2+\lambda^2}}
                 +\frac{(1-p)^2}{\sqrt{(1-p)^2+\lambda^2}}
 \label{eq:s_Dlambda}
\end{equation}
decreases strictly from $2$ to $1$. There is exactly one root $\lambda_*$ of $A(\lambda)=D(\lambda)$. For sums below its $C_*$ the smaller factor cannot exceed $C<C_*$; for sums above $C_*$ even the largest attainable $D$ is smaller than $C_*$. Allocations different from the strict fixed-sum maximum have lower $D$. This proves the unique global strength optimum within the stated family, including exclusion of all boundary alternatives.

\textit{Algebraic nature of the root.} Eliminating the two square roots from $A(\lambda)=D(\lambda)$ shows that $\lambda_*$ is a root of
\begin{equation}
\begin{aligned}
 Q_p(\lambda)={}&3\lambda^7-4(1-2\sigma)\lambda^6+2(1+2\sigma^2)\lambda^5+4(2\sigma^2+2\sigma-1)\lambda^4
 +(4\sigma^3+24\sigma^2-16\sigma+3)\lambda^3\\
 &-8\sigma^2(1-\sigma)\lambda^2-4\sigma^2(\sigma^2+3\sigma-1)\lambda-8\sigma^4,
 \qquad \sigma=p(1-p).
\end{aligned}
 \label{eq:s_septic}
\end{equation}
The polynomial depends on $p$ only through $\sigma$, reflecting the symmetry $p\leftrightarrow1-p$, $G_1\leftrightarrow G_2$. To identify the physical root, write the balance as $u+w=1$ with $u=(\lambda-p^2)/\sqrt{\lambda^2+p^2}$ and $w=[\lambda-(1-p)^2]/\sqrt{\lambda^2+(1-p)^2}$. Both are strictly increasing, both are smaller than $1$, and $u+w<1$ at $\lambda=\max[p^2,(1-p)^2]$. For every $\lambda>\lambda_*$ one therefore has $u,w\in(0,1)$ and $u+w>1$, so none of the sign combinations $\pm u\pm w=1$ generated by squaring can hold. The physical root $\lambda_*$ is thus the largest real root of $Q_p$. At $p=1/2$, $Q_{1/2}(\lambda)=(3\lambda-2)(4\lambda^2+1)^3/64$, so $\lambda_*=2/3$. For $p=17/20$, $Q_p$ (with denominators cleared) is irreducible modulo $37$ and hence over $\mathbb Q$, and its factorization modulo $541$ has degrees $(2,1,1,1,1,1)$; a transitive subgroup of $S_7$ containing a transposition is $S_7$. Its Galois group is therefore $S_7$, which is not solvable, so no expression of $\lambda_*(p)$ in radicals exists for general $p$. By symmetry $\lambda_*'(1/2)=0$, and implicit differentiation gives $\lambda_*''(1/2)=64/75$ and
\begin{equation}
 C_*(p)=G_1^*+G_2^*=\frac85+\frac{288}{625}\left(p-\frac12\right)^2+O\left[\left(p-\frac12\right)^4\right],
 \label{eq:s_C_expansion}
\end{equation}
which is a local expansion about $p=1/2$. Near $p=1$, numerical extrapolation gives $C_*(p)-[1+p/\sqrt{1+p^2}]\simeq(1-p)^2/4$. The curve in Fig.~2(b) of the main text is computed from the exact root.

The optimum strengths are independent of even $n$ because $x\mapsto2^{-(n+1)/2}x^n$ is strictly increasing for $x>0$. At $p=1/2$, symmetry gives $G_1=G_2$ and the balance gives $G_1=G_2=4/5$. For $p>1/2$, the strictly increasing map $G/\sqrt{1-G^2}$ in Eq.~\eqref{eq:s_multiplier} implies $G_1<G_2$.

Start at $G_1(0)=p/\sqrt{1+p^2}$, $G_2(0)=1$. Put $t=F_2$ and $G_2(t)=\sqrt{1-t^2}$. Preserve the level balance by solving locally for $g(t)=G_1(t)$:
\begin{samepage}
\begin{equation}
 g(t)+\sqrt{1-t^2}=1+p\sqrt{1-g(t)^2}+(1-p)t.
 \label{eq:s_balance_perturb}
\end{equation}
Here $t=F_2$ measures the small retained coherence introduced in the formerly projective setting, and $g(t)$ adjusts the other strength to preserve the equality of the limiting MABK amplitudes.\par
\end{samepage}
The derivative with respect to $g$ of the left side minus the right side is positive, so a differentiable branch exists near $t=0$. Differentiation gives
\begin{equation}
 \left(1+\frac{pg(t)}{\sqrt{1-g(t)^2}}\right)g'(t)
 =1-p+\frac{t}{\sqrt{1-t^2}}.
 \label{eq:s_implicit}
\end{equation}
Define the balanced factor $C(t)=g(t)+\sqrt{1-t^2}$. Since $g(0)/\sqrt{1-g(0)^2}=p$,
\begin{equation}
 C'(0)=g'(0)=\frac{1-p}{1+p^2}>0,\qquad0<p<1.
 \label{eq:s_improvement}
\end{equation}
Here $C'(0)$ is the rate of change of the \textit{balanced correlation factor} with respect to the second setting's quality $t$, not a derivative with respect to $p$ or the Bell value itself. The corresponding derivative of the common Bell value is $2^{-(n+1)/2}nC(0)^{n-1}C'(0)>0$. Hence two strictly weak settings improve the weak--projective optimum for every fixed $0<p<1$ and every even $n$.

As $p\to1^-$, the unique multiplier root tends to $\lambda=1$: its limiting balance is $1+\lambda/\sqrt{1+\lambda^2}=1+1/\sqrt{1+\lambda^2}$. Thus
\begin{equation}
 (G_1^*,G_2^*)\longrightarrow(1/\sqrt2,1),\qquad
 R_{n,*}^{\rm ww},R_{n,*}^{\rm wp}\longrightarrow
 2^{-(n+1)/2}(1+1/\sqrt2)^n.
 \label{eq:s_limit}
\end{equation}
For $n=4$ the normalized limit is $1.501301$, or $6.005204$ before normalization. Although the asymptotic Bell value remains finite, an exactly absent setting at $p=1$ cannot provide conditional data.

For site-dependent $(G_{j,0},G_{j,1},p_j)$, define $A_j=G_{j,0}+G_{j,1}$ and $D_j=1+p_j\sqrt{1-G_{j,0}^2}+(1-p_j)\sqrt{1-G_{j,1}^2}$. The even-party reference-phase expression is
\begin{equation}
 B_{\boldsymbol\chi,\mathrm B}^{(n)}=2^{-(n+1)/2}
 \prod_{j:\chi_j=1}A_j\prod_{j:\chi_j=2}D_j.
 \label{eq:s_nonuniform}
\end{equation}
Here $B_{\boldsymbol\chi,\mathrm B}^{(n)}$ is the MABK parameter of one specific combination with site-dependent amplitudes. The two products separate the sites at which an earlier or later observer is selected.
Each $\chi_j$ can be chosen independently in the minimum over all combinations, so
\begin{equation}
 \min_{\boldsymbol\chi}B_{\boldsymbol\chi,\mathrm B}^{(n)}
 =2^{-(n+1)/2}\prod_j\min(A_j,D_j).
 \label{eq:s_nonuniform_min}
\end{equation}
Without constraints coupling the site calibrations, maximizing this positive product at fixed $p_j$ is equivalent to maximizing every local minimum separately. The previous unique strength solution applies with $p$ replaced by $p_j$. Equal $p_j$ therefore admits equal optimal strengths without loss in this family. This factorization of the optimization does not apply automatically to a common WW\.{Z}B objective or to constraints coupling the sites.

\section{Source white noise and shared-violation thresholds}\label{sec:s_noise}
For the state in Eq.~\eqref{eq:s_source}, let $O^{\boldsymbol\chi}_{\boldsymbol x}$ be the tensor product of the selected observers' effective outcome observables. Its trace is zero, because
\begin{equation}
 \operatorname{Tr} O^{\boldsymbol\chi}_{\boldsymbol x}
 =\prod_j\operatorname{Tr}\widetilde M_{j,x_j}^{(\chi_j)}=0.
 \label{eq:s_zero_trace}
\end{equation}
Here $O^{\boldsymbol\chi}_{\boldsymbol x}$ is the tensor product of the selected effective outcome observables, so its expectation is the full correlator. Tracelessness removes the white-noise contribution to that expectation.
Linearity then gives
\begin{equation}
 \operatorname{Tr}(\rho_v O^{\boldsymbol\chi}_{\boldsymbol x})
 =v\langle\mathrm{GHZ}_n|O^{\boldsymbol\chi}_{\boldsymbol x}|\mathrm{GHZ}_n\rangle,
 \qquad E_l(\boldsymbol x;v)=vE_l(\boldsymbol x).
 \label{eq:s_visibility_corr}
\end{equation}
The square-root nonselective channels are unital, so the maximally mixed component is preserved when preceding measurements are averaged. All proper-subset equatorial correlators remain zero. Consequently,
\begin{equation}
\begin{aligned}
 P_l(\boldsymbol a|\boldsymbol x;v)&=2^{-n}\left[1+vE_l(\boldsymbol x)\prod_ja_j\right]
       =vP_l(\boldsymbol a|\boldsymbol x)+(1-v)2^{-n},\\
 B_{l,X}(v)&=vB_{l,X},\qquad I_l(v)=vI_l,\qquad \Lambda_l(v)=v\Lambda_l.
\end{aligned}
 \label{eq:s_noise}
\end{equation}
Here $B_{l,X}$ and $I_l$ are linear Bell parameters, whereas $\Lambda_l$ is the complete full-correlation locality parameter. Their common linear scaling with $v$ follows from the same scaling of every full correlator.
The last equality follows because every Walsh coefficient is multiplied by the same nonnegative $v$. The complete-distribution locality condition is $v\Lambda_l\leq1$, by the same shared-sign construction as in Sec.~\ref{sec:ww}. Thus the corresponding all-combination criterion is $v\min_l\Lambda_l>1$. For the positive branch of a chosen linear Bell parameter, the criterion is $v\min_lB_{l,X}>1$. Their critical visibilities are the reciprocals of the respective pure-source minima when those minima exceed $1$; if not, no $v\leq1$ gives strict sharing of that test.

In particular, the general Mermin and MABK values at the retained reference phases are
\begin{equation}
\begin{aligned}
 B_{l,\mathrm M}^{(n)}(v)&=\frac{v}{2C_{n,\mathrm M}}[P_+(l)+P_-(l)],\\
 B_{l,\mathrm B}^{(n)}(v)&=v2^{-(n+1)/2}\left[P_+(l)+\cos\frac{(n-1)\pi}{2}P_-(l)\right],\\
 P_\pm(l)&=(G_1\pm G_2)^{n-l}(q_1\pm q_2)^l.
\end{aligned}
 \label{eq:s_noisy_bell}
\end{equation}
The first line uses the real-part Mermin axes $T=0$; the second uses $T=-\phi_n$. The expression covers every class and both parities. Local bounds remain $1$ because the actual outputs remain $\pm1$. This model describes global white noise at the source. The fidelity to the GHZ target is
\begin{equation}
 \mathcal F_{\mathrm{GHZ}}=v+(1-v)/2^n,
 \qquad v=\frac{2^n\mathcal F_{\mathrm{GHZ}}-1}{2^n-1}.
 \label{eq:s_fidelity}
\end{equation}
Here $\mathcal F_{\mathrm{GHZ}}=\langle\mathrm{GHZ}_n|\rho_v|\mathrm{GHZ}_n\rangle$ is the source-state fidelity. It is different from the visibility $v$ and from the retained-coherence factors $F_i$.
The inversion for $v$ holds for the defined GHZ--white-noise mixture.

For even $n$ at $T=-\phi_n$, let $A=G_1+G_2$ and $D=1+pF_1+(1-p)F_2$. The geometric factorization survives white noise:
\begin{equation}
 R_n(v)=\min_lB_{l,\mathrm B}^{(n)}(v)
       =v2^{-(n+1)/2}[\min(A,D)]^n.
 \label{eq:s_noisy_min}
\end{equation}
For $v>0$, define
\begin{equation}
 \kappa_n(v)=\left(\frac{2^{(n+1)/2}}{v}\right)^{1/n},\qquad
 c_n(v)=\kappa_n(v)-1.
 \label{eq:s_noisy_c}
\end{equation}
Here $\kappa_n(v)$ is the amplitude-sum threshold required for MABK violation in an endpoint class, and $c_n(v)$ is the corresponding weak-setting strength threshold.
In the weak--projective family, $R_n(v)>1$ is equivalent to
\begin{equation}
 1+G>\kappa_n(v),\qquad1+p\sqrt{1-G^2}>\kappa_n(v).
 \label{eq:s_noisy_endpoints}
\end{equation}
For $0<c_n(v)<1$, these inequalities yield
\begin{equation}
 c_n(v)<G<\sqrt{1-[c_n(v)/p]^2},\qquad
 p>p_{\mathrm{crit},\mathrm B}^{(n)}(v)=\frac{c_n(v)}{\sqrt{1-c_n(v)^2}}.
 \label{eq:s_noisy_interval}
\end{equation}
The probability inequality is the necessary and sufficient condition for the two strength boundaries to be ordered. If $c_n(v)\geq1$, or if the required probability is at or above $1$, no operational $0<p<1$ interval exists. The case $v=0$ has no violation and is excluded from the inverse-power definition.

Since $dc_n/dv=-\kappa_n(v)/(nv)<0$ and $d[c/\sqrt{1-c^2}]/dc>0$, decreasing visibility raises the lower strength boundary and the probability threshold, while lowering the upper boundary. The interval collapses at the optimized visibility threshold
\begin{equation}
 v_{\mathrm{crit},\mathrm B}^{\mathrm{wp}}(n,p)
 =\frac{2^{(n+1)/2}}{[1+p/\sqrt{1+p^2}]^n}.
 \label{eq:s_noisy_vwp}
\end{equation}
This critical visibility is the infimum of visibilities with shared MABK violations after optimizing the weak strength at fixed $n,p$ within the weak--projective family.
At equality there is no strict violation; the boundaries meet at $G=p/\sqrt{1+p^2}$. Even if $p$ can approach $1$, weak--projective sharing requires
\begin{equation}
 v>\frac{2^{(n+1)/2}}{(1+1/\sqrt2)^n}.
 \label{eq:s_noise_wp_limit}
\end{equation}
This is a strict requirement for some operational $p<1$, with $p=1$ itself only a limiting reference.

For any fixed $v>0$, multiplication of the objective by $v$ leaves its maximizer unchanged. Therefore the optimal weak--projective strength and the unique two-weak optimum in Sec.~\ref{sec:s_opt} also optimize the noisy common MABK value. Their actual maxima are
\begin{samepage}
\begin{equation}
 R_{n,*}^{\mathrm{wp}}(v;p)=vR_{n,*}^{\mathrm{wp}}(p),\qquad
 R_{n,*}^{\mathrm{ww}}(v;p)=v2^{-(n+1)/2}C_*(p)^n,
 \label{eq:s_noisy_optima}
\end{equation}
where $C_*(p)=G_1^*+G_2^*=1+pF_1^*+(1-p)F_2^*$ is found from the same unique multiplier root as before. In particular, the strengths do not depend on $v$ or on even $n$, while the maximum value does. At $v=0$ every strength pair has value zero and uniqueness is lost.\par
\end{samepage}

The critical visibility with two weak settings is
\begin{equation}
 v_{\mathrm{crit},\mathrm B}^{\mathrm{ww}}(n,p)=\frac{2^{(n+1)/2}}{C_*(p)^n}
 <v_{\mathrm{crit},\mathrm B}^{\mathrm{wp}}(n,p),\qquad0<p<1.
 \label{eq:s_noisy_vww}
\end{equation}
The two critical visibilities refer to the two-weak and weak--projective families at identical Bell coefficients, phase, and setting probability.
The strict inequality follows from the strict finite-$p$ improvement of the balanced factor, not from a two-dimensional numerical search. Whenever $v_{\mathrm{crit}}^{\mathrm{ww}}<1$, the interval
\begin{equation}
 v_{\mathrm{crit},\mathrm B}^{\mathrm{ww}}<v\leq
 \min\{1,v_{\mathrm{crit},\mathrm B}^{\mathrm{wp}}\}
 \label{eq:s_noise_advantage}
\end{equation}
allows all classes to violate the chosen MABK inequality with two weak settings, while no weak--projective strength does so at that $p$ and those reference axes. Failure of MABK alone would not certify locality of a weak--projective distribution; the complete criterion closes this gap as follows.

\textit{Separation with the complete criterion.} Fix $n=4$, $T=-3\pi/4$, and $p=17/20$, and write $g=p/\sqrt{1+p^2}$ and $R_*=(1+g)^4/\sqrt{32}=R^{\mathrm{wp}}_{4,*}$. We show that in the weak--projective family
\begin{equation}
 \max_{0\leq G\leq1}\ \min_{0\leq l\leq4}\Lambda_l(G)=R_*.
 \label{eq:s_slice}
\end{equation}
At $G=g$ every MABK class value equals $R_*$, and $\Lambda_l\geq B^{(4)}_{l,\mathrm B}$ gives the lower bound. For the upper bound, three ranges of $G$ suffice. With $z_r$ from Eq.~\eqref{eq:s_hom}, $\Rea(e^{-3\pi i/4}z_r)=(\operatorname{Im}z_r-\Rea z_r)/\sqrt2$, so homogeneous values are exact rational multiples of $1/\sqrt2$ for rational amplitudes.

(i) $0\leq G\leq16/25$. Lemma~\ref{lem:mono} gives $\Lambda_0(G)\leq\Lambda_0(16/25)=5738083/(3125000\sqrt2)=1.2983800\ldots<R_*=1.3028163\ldots$.

(ii) $16/25\leq G\leq g$. Consider $l=1$: three early factors $G\pm i$ and one late factor $p\pm iq$. Relative to the ideal phases $\pm\pi/4$, an early factor deviates by at most $\arctan[(1-G)/(1+G)]\leq0.36/1.64$, and the late factor by at most $\arctan[|p-q|/(p+q)]\leq0.055/1.645$, because $0.795<q<0.805$ on this range. The total deviation is below $0.693<\pi/4$. The ideal Walsh phases $-3\pi/4+(4-2r)\pi/4$ lie at distance $\pi/4$ from the nearest zero of the cosine, so every Walsh coefficient keeps its ideal sign. In the ideal case all 16 coefficients are nonzero with equal modulus and MABK attains $\Lambda$; hence on this range $\Lambda_1=B^{(4)}_{1,\mathrm B}=(1+G)^3(1+p\sqrt{1-G^2})/\sqrt{32}$. Its logarithmic derivative $3/(1+G)-pG/[\sqrt{1-G^2}(1+p\sqrt{1-G^2})]$ is positive, since the first term exceeds $3/1.65$ and the second is below $0.85\times0.65/0.75$. Thus $\Lambda_1(G)\leq B^{(4)}_{1,\mathrm B}(g)=R_*$.

(iii) $g\leq G\leq1$. Consider $l=4$. At $G=g$ the four late factors deviate in total by less than $4(0.055/1.645)<\pi/4$, so the same sign argument gives $\Lambda_4(g)=B^{(4)}_{4,\mathrm B}(g)=R_*$. Since $q$ decreases as $G$ increases, Lemma~\ref{lem:mono} gives $\Lambda_4(G)\leq R_*$.

Equation~\eqref{eq:s_slice} follows. By Proposition~1 of the main text, for $v\leq1/R_*=0.7675679001\ldots$ every weak--projective strength leaves at least one Bell-local combination, with equality giving no strict violation. The two-weak optimum gives $R^{\mathrm{ww}}_{4,*}(v)>1$ for $v>1/R^{\mathrm{ww}}_{4,*}=0.7519406103\ldots$. A rational check of the second statement at $v=19/25$ is $(G_1,G_2)=(27/40,49/50)$: then $A=331/200$, $F_1>0.737$ and $F_2>0.198$ give $D>A$, and $vA^4/\sqrt{32}=1.00793\ldots>1$. Hence, at this slice, the entire MABK window $1/R^{\mathrm{ww}}_{4,*}<v\leq1/R^{\mathrm{wp}}_{4,*}$ separates the two instrument families in complete-sharing capability at identical $p$, axes, and visibility. The argument does not optimize the two-weak family over other Bell inequalities.

The dotted curve in Fig.~3(b) of the main text is the numerical complete-criterion threshold $v^{\mathrm{wp}}_{\mathrm{crit},\Lambda}(p)=[\max_G\min_l\Lambda_l]^{-1}$ at $T=-3\pi/4$, obtained by sampling $G$ on 600 points, refining the best sample, and taking the reciprocal. For $0.7\leq p<1$ it lies within $10^{-3}$ of Eq.~\eqref{eq:s_noisy_vwp} on this grid; this is a numerical observation, not an equality. For smaller $p$ it falls below Eq.~\eqref{eq:s_noisy_vwp}: at $p=0.65$, $v=0.99$, and $G=0.513$ the five values $v\Lambda_l$ are $(1.004797,1.004733,1.004529,1.004829,1.031044)$, whereas the optimized weak--projective MABK value is $0.997151$. Varying the total phase can lower the threshold further; at $p=0.7$, $v=0.9224$, $G=0.5563$, and $T=0.8709$ the minimum of $v\Lambda_l$ is $1.000446$, while the MABK value at the reference phase is $0.999470$. At $p=0.60$ the reference-phase value is $1.0385>1$. Outside the slice of Eq.~\eqref{eq:s_slice}, the window between Eqs.~\eqref{eq:s_noisy_vwp} and \eqref{eq:s_noisy_vww} is therefore established only as a separation for the MABK inequality.

For $n=4$, $p=.85$, the unchanged strength optima are $G_*^{\mathrm{wp}}=.6476484201$ and $(G_1^*,G_2^*)=(.6743097565,.9818333535)$. The corresponding thresholds are $.7675679001$ and $.7519406103$. At $v=.76$, only the two-weak optimum exceeds the normalized bound. Table~\ref{tab:s_werner} provides explicit values and the weak--projective intervals.

\begin{table}[t]
\caption{Noisy four-party MABK sharing at $p=.85$. The strengths maximizing each family's common Bell value remain fixed as $v$ changes. Every interval is open; equality gives no strict violation. Values are normalized to local bound $1$.}\label{tab:s_werner}
\begin{ruledtabular}\begin{tabular}{cccc}
$v$&Weak--projective strength interval&$R_{4,*}^{\mathrm{wp}}(v)$&$R_{4,*}^{\mathrm{ww}}(v)$\\\hline
1.00&$(.542211,.770123)$&1.302816&1.329892\\
.90&$(.583373,.727299)$&1.172535&1.196903\\
.80&$(.630689,.670414)$&1.042253&1.063914\\
.76&Empty&.990140&1.010718
\end{tabular}\end{ruledtabular}
\end{table}

For the equal-strength unbiased family, with either parity,
\begin{samepage}
\begin{equation}
 R_n^{\mathrm{eq}}(v)=v2^{(n-1)/2}[\min(G,r)]^n,\qquad
 r=\frac{1+\sqrt{1-G^2}}2.
 \label{eq:s_noisy_equal}
\end{equation}
Here $R_n^{\mathrm{eq}}(v)$ is the minimum MABK parameter for the equal-strength unbiased reference family, and $r$ is its common later attenuation.\par
\end{samepage}
Let $a_n(v)=2^{(1-n)/(2n)}v^{-1/n}$. The exact sharing interval is
\begin{equation}
 a_n(v)<G<\sqrt{1-[2a_n(v)-1]^2},\qquad a_n(v)<\frac45.
 \label{eq:s_noisy_equal_interval}
\end{equation}
Here $a_n(v)$ is the visibility-dependent all-first amplitude threshold for equal strengths; $a_n(v)<4/5$ makes the interval nonempty. Its optimum remains $G=r=4/5$, and its visibility threshold is $2^{(1-n)/2}(5/4)^n$. For $n=4$ this equals $.8631674575$. This result concerns equal strengths and equal setting probabilities, rather than the weak--projective family.

For weak--projective measurements at $p=1/2$ and even $n$, the optimized value is instead
\begin{equation}
 R_{n,*}^{\mathrm{wp}}(v;1/2)=\frac{v}{\sqrt2}
 \left(\frac{1+1/\sqrt5}{\sqrt2}\right)^n.
 \label{eq:s_noisy_size}
\end{equation}
This optimized Bell value keeps the earlier settings equiprobable in the weak--projective family and compares system sizes at the same source visibility.
Writing $\eta=(1+1/\sqrt5)/\sqrt2>1$, strict sharing requires $n>\log(\sqrt2/v)/\log\eta$. The smallest allowed even integer is $2[\lfloor\log(\sqrt2/v)/(2\log\eta)\rfloor+1]$. It is $16,18,20,24,26$ at $v=1,.95,.90,.85,.80$, respectively. These comparisons hold visibility fixed while changing $n$; a source whose visibility itself decreases with $n$ must be assessed using its actual $v(n)$. For fixed positive $v$, the large-$n$ limit of the probability threshold remains $(\sqrt2-1)/\sqrt{2\sqrt2-2}$.

\def\baselinestretch{1}\selectfont
\bibliography{references}